\documentclass[a4paper,11pt]{article}
\usepackage[T1]{fontenc}
\usepackage{helvet}
\usepackage{amsmath,amssymb,mathpazo,graphicx,float,geometry,xcolor,titlesec,fancyhdr,microtype,hyperref}
\hypersetup{hypertexnames=false,hidelinks,pdftitle={Can Employers Train AI on Workers' Skills and Physical Traits? Insights from Japanese Law on Managerial Prerogative, Restoration, and Machine Unlearning},pdfauthor={Yuki Okamura, Tomoya Yamashita, Miho Ikeda, Masanobu Kii}}
\titleformat*{\section}{\large\bfseries\sffamily\color{black}}
\titleformat*{\subsection}{\normalsize\bfseries\sffamily\color{black}}
\titleformat*{\subsubsection}{\normalsize\bfseries\sffamily\color{black}}
\titleformat{\paragraph}[block]{\normalsize\bfseries\sffamily\color{black}}{\theparagraph}{.6em}{}
\begin{document}
\setlength{\abovedisplayskip}{9pt}
\setlength{\belowdisplayskip}{9pt}
\setlength{\abovedisplayshortskip}{9pt}
\setlength{\belowdisplayshortskip}{9pt}
\raggedbottom
\thispagestyle{plain}
\noindent{\sffamily\fontsize{8}{10}\selectfont\color[HTML]{8A8A8A}PREPRINT \textperiodcentered{} 2026}\par\bigskip
\begin{center}
\rule{\linewidth}{1.4pt}\par\medskip
{\Large\bfseries\sffamily Can Employers Train AI on Workers' Skills\\[2pt] and Physical Traits?\par}\medskip
{\normalsize\sffamily Insights from Japanese Law on Managerial Prerogative,\\ Restoration, and Machine Unlearning\par}\smallskip
\rule{\linewidth}{.4pt}\par\medskip
Yuki Okamura\textsuperscript{*}\quad Tomoya Yamashita\quad Miho Ikeda\quad Masanobu Kii\\[2pt]
{\small\itshape NTT Social Informatics Laboratories, NTT, Inc., Tokyo, Japan}\\[2pt]
{\small\textsuperscript{*}\href{mailto:yu.okamura@ntt.com}{\textsf{yu.okamura@ntt.com}}}
\end{center}
\section*{Abstract}

Advances in artificial intelligence enable employers to digitise workers' skills and physical traits to train systems capable of reproducing those skills and traits and thereby substituting for the workers from whom the training data are derived. This raises a novel question: when may employers direct workers to cooperate in AI training, and what remedies should follow when such a direction is unlawful? Drawing primarily on Japanese labour and civil law, this article identifies a worker's interest, termed the ``interest in not being learned by AI'', in avoiding employment loss, skill devaluation, and diminished labour-market competitiveness. It develops a two-stage framework for determining when employers may direct workers to cooperate in AI training: the direction must have a contractual basis and, if such authority exists, its exercise must not constitute an abuse of rights. The abuse-of-rights assessment is structured through a primary matrix comparing the employer's investment in the acquisition or development of the relevant skills, or in enhancing the economic value of the relevant traits, with the worker's own contribution, supplemented by a second matrix comparing the degree of worker cooperation required for the digitisation of their skills and traits with the seriousness of the resulting disadvantage. The article further examines whether machine unlearning can constitute legal restoration where workers' data obtained or used pursuant to an invalid managerial direction have already influenced a trained model. It argues that, although exact unlearning and machine unlearning informed by differential privacy assess unlearning by comparison with a model trained without the data to be forgotten, legal restoration need not be confined to such an approach. A behaviourally evaluated post-unlearning model may constitute restoration where its residual capacity to reproduce the worker's skills or traits no longer creates economic risk above a legally acceptable threshold, while whether that state can actually be required should be addressed separately as a question of impossibility of performance in light of technical and economic constraints.

\vspace{7pt}\noindent\textbf{Keywords:} Machine unlearning; AI training data; Embodied skills; Physical traits; Managerial prerogative; Restoration; Japanese labour law; Abuse of rights; Impossibility of performance; AI governance

\clearpage
\section{Introduction and Preliminary Considerations}

\subsection{Purpose and Background: A Changing Relationship between Workers and Their Skills and Physical Traits}

The purpose of this article is to develop a legal framework for assessing whether---and, if so, subject to what limits---employers may exercise their managerial prerogative by directing workers to cooperate in the collection of data representing their skills and physical traits in pursuit of using those data to train AI that the employers utilise for their business. The central substantive issue here is how to reconcile employers' interest in collecting and using such data to improve the efficiency of their business operations through AI with workers' interest in preventing their embodied skills and physical traits from being made available for the development of AI systems that may substitute for their labour and thereby either displace them from employment or diminish the market value of their skills. These interests are referred to below, respectively, as ``the employers' interest in training AI'' and ``the workers' interest in not being learned by AI''. The article also examines which remedies would both protect workers effectively and remain technically and economically feasible where such a direction exceeds those limits, with particular attention to whether restoration can be achieved through machine unlearning. Although the analysis draws primarily on Japanese law, the framework may also offer insights for other jurisdictions facing similar questions.

The background to this study lies in the fundamental change in the relationship between workers and their skills and physical traits, driven by the development of information technology.

Previously, workers' skills and physical traits were embodied in the workers themselves and physically inseparable from their own bodies\footnote{Accordingly, when a firm has wished to acquire the skills possessed by a worker, it has typically done so by headhunting the very worker in whom those skills are embodied (see J.F. Coyle, G.D. Polsky, Acqui-hiring, Duke Law J. 63 (2) (2013) 281--346).}. However, information technologies capable of digitising these attributes, such as wearable devices, have now been put into practical use, making it possible to extract workers' skills and physical traits from their bodies as data and manage them independently of the workers themselves in virtual spaces\footnote{N. Kabir, Tacit knowledge, its codification and technological advancement, Electron. J. Knowl. Manag. 11 (3) (2013) 235--243, shows---citing examples such as the surgeon and the autonomous vehicle---that technological advancement makes it possible to codify human skills. This development can be situated within the broader literature on the datafication of labour, employee data, workplace surveillance, and data-driven technological change: D. McCann, A. Cruz-Santiago, Labour/data justice: a new framework for labour/regulatory datafication, J. Law Soc. 49 (4) (2022) 658--680, https://doi.org/10.1111/jols.12392; M.T. Bodie, The law of employee data: privacy, property, governance, Indiana Law J. 97 (2) (2022) 707--754; I. Ajunwa, K. Crawford, J. Schultz, Limitless worker surveillance, Calif. Law Rev. 105 (2017) 735--776; B. Rogers, The law and political economy of workplace technological change, Harv. Civ. Rights-Civ. Liberties Law Rev. 55 (2) (2020) 531--584; A. Bernhardt, L. Kresge, R. Suleiman, The data-driven workplace and the case for worker technology rights, ILR Rev. 76 (1) (2023) 3--29, https://doi.org/10.1177/00197939221131558.}. With the rapid development of AI, this kind of data is increasingly used to train machine learning models, resulting in trained models capable of performing tasks traditionally carried out by human workers, such as controlling industrial machines, operating computer systems, and generating content. This technologically driven change is illustrated in Figure 1.

\begin{figure}[H]
\centering
\includegraphics[width=\linewidth]{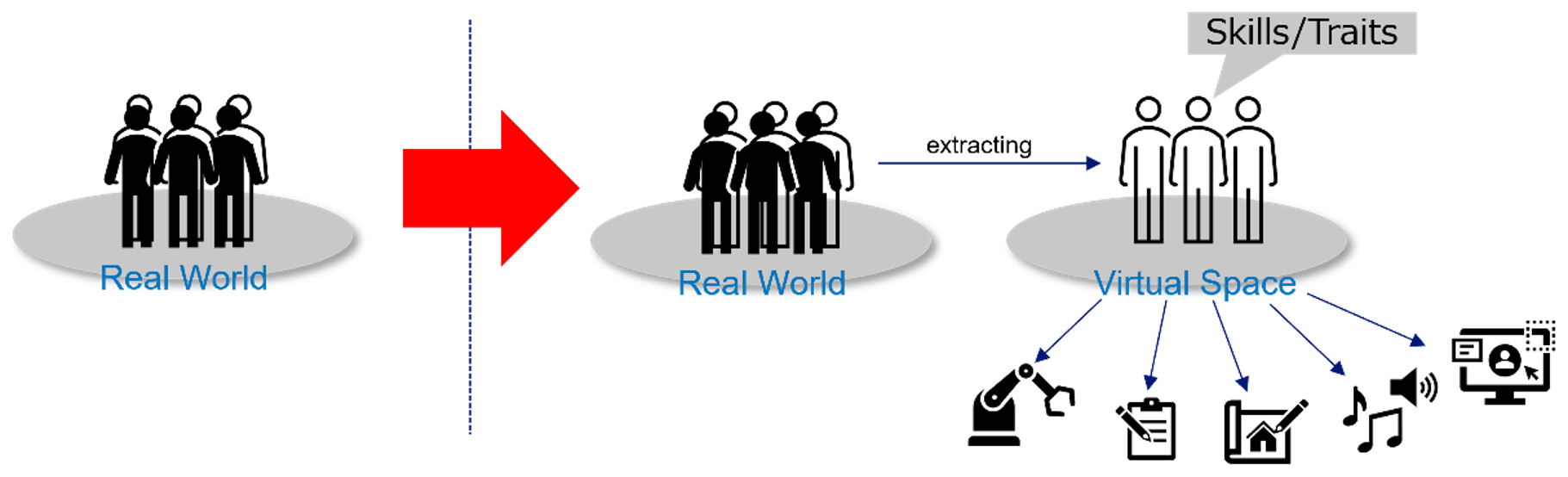}
\caption{Change in the Relationship between Workers and their Skills and Physical Traits}
\label{fig:1}
\end{figure}

This can profoundly alter the need for human workers in conducting business activities. AI systems developed by training models on comprehensive datasets concerning workers' skills and physical traits can allow employers, typically companies, to conduct their business activities without relying on the very workers from whom such data are derived\footnote{A concrete example can be found in programming, a field in which labour substitution by AI has advanced significantly (O. Demirci, J. Hannane, X. Zhu, Who is AI replacing? The impact of generative AI on online freelancing platforms, Manag. Sci. 71 (10) (2025) 8097--8108, https://doi.org/10.1287/mnsc.2024.05420).}. AI systems may perform certain tasks more efficiently than human workers because they operate without certain constraints associated with the human body---for example, they do not experience physical fatigue or suffer from illness or injury, and AI systems themselves do not require the protections afforded to human workers by labour-law rules on working time and occupational health and safety. Employers may therefore have a strong incentive to substitute AI for human workers.

\subsection{Need for Study from Labour Law Perspective and Setting Research Questions}

This development may pose a serious threat to workers' interests. In particular, AI trained on data representing workers' skills or physical traits may displace the very workers from whom those data were derived\footnote{Recent studies have begun expressly to address the problem that data derived from workers may be used to automate those same workers' labour (M. Rättzén, Bridging the workers' data value gap in the age of corporate automation, Columbia J. Law Arts 49 (1) (2025) 71--162, pp. 74--80, 110--118, https://doi.org/10.52214/jla.v49i1.14439; P.T. Kim, R.H. Leavitt, Data rights for workers, Boston Univ. Law Rev. 106 (2) (2026) 615--673, pp. 646--647, 668--673). Although this literature examines worker-derived data and outputs, the value extracted from them, and collective governance over their use, it does not develop the distinct employment-contract question examined here. This article shifts the focus upstream by asking whether an employer may require workers to render the embodied productive capacities from which such outputs originate---namely, their skills and physical traits---into a machine-reproducible form for AI training.}. This may place them at a serious disadvantage, most notably by increasing their risk of dismissal on grounds of redundancy and diminishing or eliminating their competitiveness in the labour market. Such harm may be difficult to remedy once an AI system of this kind has been placed on the market and widely adopted.

These risks are also legally significant under Japanese law. Article 627(1) of the Civil Code provides, in principle, that either party may terminate an employment contract of indefinite duration by giving notice. An employer's freedom to dismiss is, however, restricted by Article 16 of the Labor Contracts Act, which provides: ``If a dismissal lacks objectively reasonable grounds and is not considered to be appropriate in general societal terms, it is treated as an abuse of rights and is invalid.'' The disappearance of the work performed by an employee may contribute to a finding of objectively reasonable grounds for an economic dismissal, although the employer must also, among other things, have made adequate efforts to avoid dismissal. The elimination of work through AI may therefore increase a worker's risk of losing employment, notwithstanding the protection afforded by Article 16.

Moreover, Article 521(1) of the Civil Code recognises the freedom to decide whether to enter into a contract. Employers are therefore, in principle, free to decide whether to hire a particular worker\footnote{Mitsubishi Jushi case, Supreme Court (Grand Bench), 12 December 1973, Minshū, vol. 27, no. 11, p. 1536 (in Japanese).}. Even if an employer reassigns a worker to another role as part of its efforts to avoid dismissal, the worker's former occupation may still disappear from the wider labour market. As AI-driven products become widespread, considerations of economic rationality and efficiency may lead such work to be regarded as no longer appropriate for human performance. A worker may possess advanced skills in that occupation and wish to continue performing decent work that makes use of them. Nevertheless, labour-market matching may no longer provide a realistic opportunity to do so, and the worker has no general legal entitlement to be hired by another employer to perform such work. The harm at issue therefore extends beyond the loss of the worker's current position to the devaluation of acquired skills and the loss of occupational opportunities.

To prevent such potentially irreversible harm, a crucial question arises from the workers' perspective: should workers be able to refuse to cooperate in the collection of data representing their skills or physical traits where the employer seeks to use those data for AI training? This concern corresponds to the ``workers' interest in not being learned by AI'' defined above. This expression does not denote a freestanding right. Rather, it serves as shorthand for workers' interest in avoiding two forms of economic harm arising from AI being trained on data derived from their skills or physical traits: the loss of employment caused by the resulting AI systems substituting for their labour; and the diminution of their competitiveness in the labour market caused by the devaluation of the skills or economically valuable traits that those systems have learned to reproduce. Conversely, from the employer's perspective, the issue is whether it may direct workers to cooperate in collecting such data in pursuit of using them to train AI. This reflects the ``employers' interest in training AI'' defined above. Absent public protection or other institutional safeguards, protecting the workers' interest may constrain employers' ability to train and deploy AI, whereas giving priority to the employers' interest may expose workers to the harms identified above. To that extent, the two interests stand in a trade-off relationship. The legal task is therefore to reconcile them in the context of AI training.

Against this background, this article addresses two research questions. RQ1 asks whether---and, if so, subject to what limits---an employer may lawfully exercise its managerial prerogative by directing workers to cooperate in the collection of data representing their skills or physical traits in pursuit of using those data for AI training. RQ2 asks what legal remedies would be effective and feasible where the employer's exercise of its managerial prerogative exceeds the limits identified under RQ1.

\subsection{Relationship to Data Protection Law}

To be sure, data-protection law is relevant to the issues examined here. Article 6(1) of the GDPR sets out the lawful bases for the processing of personal data, including the data subject's consent under Article 6(1)(a). Under Japan's Act on the Protection of Personal Information (hereinafter ``APPI''), Article 20(2) regulates the acquisition of special care-required personal information without the data subject's prior consent, while Article 27(1) regulates the provision of personal data to third parties without prior consent. Provisions concerning erasure and cessation of use are also relevant, including Article 17 of the GDPR and Article 35 of the APPI.

Nevertheless, data-protection law does not fully capture the problem addressed in this article. Where data relating to workers' skills or traits are transformed into statistical features, learned patterns, or model parameters, the resulting information may not always fall within the definition of ``personal data'' under Article 4(1) of the GDPR or ``personal information'' under Article 2(1) of the APPI, particularly where the possibility of identifying the individuals concerned has been eliminated or substantially reduced. As a matter of legislative policy, moreover, certain forms of data collection or processing for AI development may be placed outside some of the stricter protections ordinarily afforded by data-protection law\footnote{In 2026, the Japanese Diet enacted amendments to the APPI that, among other things, relax consent requirements for certain forms of data use, including specified uses for statistical analysis and similar purposes that are not intended to produce decisions concerning particular individuals. The amendments were enacted on 10 July 2026 and promulgated on 17 July 2026 as Act No. 56 of 2026.}.

More importantly, the distinctive harm at issue lies not merely in the unlawful collection, retention, or processing of personal data. It also lies in the use of workers' embodied abilities as a technical resource for training AI models capable of reproducing or substituting for their labour, and thereby diminishing the value of that labour. Accordingly, workers' interest in not being learned by AI is presented here as a broader interest that cannot be fully subsumed under existing data-protection law. Its protection requires the collection of data, their use for AI training, and the resulting economic and labour-market consequences to be assessed as an integrated whole. Even where a data subject is entitled to request the erasure of data under data-protection law, that remedy ordinarily concerns data retained in a form linked to an identified or identifiable individual. It does not necessarily give rise to a freestanding right to require machine unlearning from a model trained using those data, of the kind examined in this article. The balancing of interests between workers and employers in this context cannot be resolved by data-protection law alone. It requires separate consideration of the rules and remedies governing the employment relationship, including those arising under labour law and the law of contract.

The problem identified here is confined neither to data relating to an identified or identifiable individual nor to the employment context; comparable disadvantages may also arise in other relationships where data are collected and used for AI training. Because those contexts are diverse and require context-specific analysis, this article focuses on workers' skills and physical traits as a paradigmatic setting in which the problem is both technologically realistic and legally concrete. In this setting, disadvantages such as loss of employment and diminished competitiveness in the labour market can be identified with particular clarity. Existing scholarship has examined consent and other lawful bases for AI training in the context of data-protection law\footnote{See, e.g., P.R. Trigo Kramcsák, Can legitimate interest be an appropriate lawful basis for processing Artificial Intelligence training datasets?, Comput. Law Secur. Rev. 48 (2023) 105765, https://doi.org/10.1016/j.clsr.2022.105765; T. Kuru, Lawfulness of the mass processing of publicly accessible online data to train large language models, Int. Data Priv. Law 14 (4) (2024) 326--351, https://doi.org/10.1093/idpl/ipae013; W. Li, Y. Zhang, Q. Zheng, A. Li, How the legal basis for AI training is framed in data protection guidelines and interventions: comparative perspectives and the prospect of global convergence, Int. Data Priv. Law 16 (2) (2026) ipaf032, https://doi.org/10.1093/idpl/ipaf032.}. In the employment context, scholars have further argued that the structural imbalance between the parties---whereby workers are at a bargaining-power disadvantage relative to employers---calls for employment-specific safeguards that supplement general data-protection law\footnote{H.H. Abraha, A pragmatic compromise? The role of Article 88 GDPR in upholding privacy in the workplace, Int. Data Priv. Law 12 (4) (2022) 276--296, https://doi.org/10.1093/idpl/ipac015; H.H. Abraha, Regulating algorithmic employment decisions through data protection law, Eur. Labour Law J. 14 (2) (2023) 172--191, https://doi.org/10.1177/20319525231167317. See also Bodie (n 2).}. Building on this literature, this article addresses questions that data-protection law does not itself resolve by examining, from the perspective of labour law, whether employers have the contractual authority to require workers to render their embodied skills or physical traits into a machine-reproducible form, whether the exercise of such authority is lawful, and what remedies should be available in light of the relevant technical considerations.

\subsection{Japanese Law as an Illustrative Model}

Japanese law provides an appropriate setting for this inquiry because it does not contain specialised legislation directly addressing employers' collection of workers' skills-and-traits data for AI training. The issue must therefore be examined through the interaction of general civil-law doctrines, labour-law principles and data-protection legislation, including contractual obligations, abuse of rights and restorative remedies. This framework makes it possible to examine both whether an employer may lawfully require workers to cooperate in such data collection and what remedies may be available where those limits are exceeded.

Japanese law is also useful for examining the technical and economic limits of restoration. Article 121-2 of the Civil Code provides for an obligation of restoration, while Article 412-2 allows the limits of that obligation to be assessed by reference to impossibility of performance. This makes it possible to incorporate the technical feasibility and difficulty of machine unlearning into the legal analysis. To be sure, the idea of incorporating the characteristics and constraints of AI-related technologies into legal analysis is not new. Previous research has considered machine unlearning, model deletion, and other model-level interventions as possible responses where unlawfully processed data have already influenced a trained model\footnote{E. Fosch-Villaronga, P. Kieseberg, T. Li, Humans forget, machines remember: artificial intelligence and the Right to Be Forgotten, Comput. Law Secur. Rev. 34 (2) (2018) 304--313, https://doi.org/10.1016/j.clsr.2017.08.007; B.A. Juliussen, J.P. Rui, D. Johansen, Algorithms that forget: machine unlearning and the right to erasure, Comput. Law Secur. Rev. 51 (2023) 105885, https://doi.org/10.1016/j.clsr.2023.105885; T.C. Li, Algorithmic destruction, SMU Law Rev. 75 (2022) 479--506, https://doi.org/10.25172/smulr.75.3.2; J. Hutson, B. Winters, America's next `Stop Model!': model deletion, Geo. Law Technol. Rev. 8 (2024) 124--152; D. Wilf-Townsend, The deletion remedy, N.C. Law Rev. 103 (2025) 1809--1858; J. Hutson, C. Whitney, J.T. Conrad, Forget me not? Machine unlearning's implications for privacy law, Columbia Sci. Technol. Law Rev. 27 (1) (2026) 114--170, https://doi.org/10.52214/stlr.v27i1.14547. These approaches have been developed principally in privacy- and data-protection-law contexts; they do not address the distinct employment-contract-law issues examined in this article.}. Although these studies provide an important foundation, they principally examine machine unlearning and model-level interventions as mechanisms for implementing data-protection rights, privacy remedies, consumer-protection enforcement, or regulatory disgorgement. They do not address the distinct private-law question examined here: whether removing the residual influence of data provided pursuant to an invalid managerial direction may constitute restoration under the law governing invalid juridical acts, and how the obligation to effect such restoration is limited by the doctrine of impossibility of performance.

While the framework is developed through Japanese law, the underlying concepts of contractual obligations, limits on the exercise of rights and restitution are also found in other jurisdictions\footnote{For example, agreement is recognised as a source of contractual obligations under § 311(1) BGB, read together with §§ 145 et seq. and § 241 BGB, and under Articles 1101 and 1103 of the French Code civil. §§ 226 and 242 BGB and Article 1104 of the Code civil also leave room for treating the exercise of contractual rights as impermissible. As regards restitution, Articles 1178 and 1352 of the Code civil provide for restitution where a contract is annulled unless restitution in kind is impossible, while § 346 BGB provides for restitution following withdrawal from a contract.}. The framework may therefore offer insights for examining comparable questions in other jurisdictions, without suggesting that the conclusions reached under Japanese law are directly transferable to them. Detailed analysis tailored to each jurisdiction is needed, but the framework developed in this article may nevertheless provide useful guidance for such analysis.

\subsection{Structure of this Article}

In order to conduct this inquiry, this article proceeds as follows. Section 2 reviews the technologies involved in the collection of skills and traits data and the development of AI using such data. Rather than merely describing these technologies, this section organises them systematically in a manner designed to inform the subsequent legal analysis. Section 3 then classifies various types of workers in the actual workplace by focusing on the process through which their skills are acquired, and identifies the relevant interests that must be taken into account when balancing the interests of workers and employers in the context of AI training. After Section 4 provides an overview of Japanese law, Section 5 examines whether, and under what conditions, employers can direct their workers to cooperate in collecting data for AI training. Section 6 finally considers the legal effects of the relevant remedies, while reviewing the technical aspects of machine unlearning in order to clarify the content and limits of such remedies.

\section{Technical Review of the Digitisation of Workers' Skills and Traits}

This section classifies technologies for digitising workers' skills and traits to provide a factual basis for the legal analysis that follows. Given the diversity of occupations and relevant technologies, it does not attempt an exhaustive review but uses representative examples to identify legally relevant technological characteristics.

\subsection{Techniques for Digitising Skills and Substituting Physical Labour}

Physical labour is used here to mean work involving physical tasks, including not only manual work in construction or factories\footnote{S. Mekruksavanich, A. Jitpattanakul, Automatic recognition of construction worker activities using deep learning approaches and wearable inertial sensors, Intell. Autom. Soft Comput. 36 (2) (2023) 2111--2128, https://doi.org/10.32604/iasc.2023.033542; H. Al Jassmi, M. Al Ahmad, S. Ahmed, Automatic recognition of labor activity: a machine learning approach to capture activity physiological patterns using wearable sensors, Constr. Innov. 21 (4) (2021) 555--575, https://doi.org/10.1108/CI-02-2020-0018.}, but also highly skilled tasks, such as surgery, that may likewise be susceptible to technological substitution\footnote{See D. Acemoglu, D. Autor, Skills, tasks and technologies: implications for employment and earnings, in: O. Ashenfelter, D. Card (Eds.), Handbook of Labor Economics, vol. 4B, Elsevier, 2011, pp. 1043--1171, at pp. 1044--1047, observing that the substitution potential of automation technologies is not confined to traditionally low-skilled or routine work, but may extend to tasks that have historically been performed by high-skilled workers.}. The digitisation of surgical expertise serves as the principal example, and AI systems that digitise such expertise and automate surgical procedures are referred to as ``surgical AI''.

Surgical AI can be divided into two categories. The first comprises systems developed by training on data generated and accumulated through surgeons' routine performance of their professional duties. The second comprises systems developed by training on data gathered through surgeons' specific cooperation, requested expressly for training purposes.

As to the first, surgeons not infrequently perform surgical operations by directly operating a robot in real time --- such as the system exemplified by the da Vinci Surgical System --- in order to achieve more delicate movements and to reduce the burden imposed on patients by laparotomy\footnote{D. Jayne, A. Pigazzi, H. Marshall, et al., Effect of robotic-assisted vs conventional laparoscopic surgery on risk of conversion to open laparotomy among patients undergoing resection for rectal cancer: the ROLARR randomized clinical trial, JAMA 318 (16) (2017) 1569--1580, https://doi.org/10.1001/jama.2017.7219.}. During the operation of this kind of system, kinematic data --- specifically multivariate vector data such as three-dimensional spatial coordinates, rotation matrices, linear velocities, angular velocities, and the gripper angle are obtained, together with video data, consisting of stereo images from the endoscopic cameras and synchronised frame-by-frame with the kinematic data mentioned above\footnote{N. Hashemi, M.B.S. Svendsen, F. Bjerrum, et al., Acquisition and usage of robotic surgical data for machine learning analysis, Surg. Endosc. 37 (2023) 6588--6601, https://doi.org/10.1007/s00464-023-10214-7; A.J. Hung, J. Chen, I.S. Gill, Automated performance metrics and machine learning algorithms to measure surgeon performance and anticipate clinical outcomes in robotic surgery, JAMA Surg. 153 (8) (2018) 770--771, https://doi.org/10.1001/jamasurg.2018.1512.}. It should be noted that these data are collected through the surgeon's ordinary operative tasks, without requiring any intentional or additional effort by the surgeon to acquire training data. Surgical AI can be trained on such data. Moreover, although surgery---involving movements with depth---requires multivariate data of at least three dimensions, techniques to generate such higher-dimensional data are emerging even without it, for instance from two-dimensional sources such as actual surgical videos\footnote{S. Narasimhan, M.K. Turkcan, M. Ballo, S. Choksi, F. Filicori, Z. Kostic, Monocular 3D tooltip tracking in robotic surgery---building a multi-stage pipeline, Electronics 14 (10) (2025) 2075, https://doi.org/10.3390/electronics14102075.}.

As to the second, to pursue a higher level of task substitution, surgical AI is expected to be built not only on such ordinarily collected data but also on data gathered through surgeons' dedicated, purpose-specific cooperation for the acquisition of training data. For instance, annotations are sometimes created through interviews with surgeons: first, in order to divide a series of actions that are in reality performed as a continuous sequence into several categories, by predefining surgical gestures (surgemes) and labelling each with the start and end timing of the action together with its name; and second, in order to select, from among all the data, the training data which can be most promising for enabling the surgical AI to achieve high-skill performance, by having surgeons evaluate and score the individual data associated with each surgeme\footnote{Y. Gao, S.S. Vedula, C.E. Reiley, et al., JHU-ISI Gesture and Skill Assessment Working Set (JIGSAWS): a surgical activity dataset for human motion modeling, in: Modeling and Monitoring of Computer Assisted Interventions (M2CAI), MICCAI Workshop, 2014.}. In addition, kinematic data and video data are sometimes collected by having surgeons repeatedly perform the basic intraoperative actions that one particularly wishes the surgical AI to learn, in an environment established specifically for data collection---that is, in a setting that is not part of ordinary clinical practice.\footnote{Ibid.}

These examples identify two legally relevant factors: whether AI development requires specific efforts or active participation on the part of workers, and the extent to which the resulting system may substitute for their labour.

\subsection{Techniques for Digitising Skills and Substituting Non-Physical Labour}

AI may substitute for a wide range of non-physical tasks performed through computers and software, including white-collar work\footnote{R. Caragnano, AI occupational exposure, language modeling and personnel selection: future perspectives of labour law, Athens J. Law 11 (1) (2025) 9--24, https://doi.org/10.30958/ajl.11-1-1.}, creative tasks\footnote{R. Abbott, E. Rothman, Disrupting creativity: copyright law in the age of generative artificial intelligence, Fla. Law Rev. 75 (6) (2023) 1141--1201.}, and certain medical diagnostic tasks\footnote{X. Liu, L. Faes, A.U. Kale, et al., A comparison of deep learning performance against health-care professionals in detecting diseases from medical imaging: a systematic review and meta-analysis, Lancet Digit. Health 1 (6) (2019) e271--e297, https://doi.org/10.1016/S2589-7500(19)30123-2.}. For comparability with the preceding discussion of physical labour, the analysis focuses on the digitisation of diagnostic expertise and refers to AI systems used for this purpose as ``diagnostic AI''.

Diagnostic AI, like surgical AI, can be divided into two types: that which requires dedicated and additional cooperation from physicians in the context of building the AI, and that which is created from data accumulated in the course of ordinary clinical workflows. Historically, Diagnostic AI began with the former category. One representative example concerns the development of a Diagnostic AI for detecting and evaluating diabetic retinopathy and diabetic macular oedema\footnote{V. Gulshan, L. Peng, M. Coram, et al., Development and validation of a deep learning algorithm for detection of diabetic retinopathy in retinal fundus photographs, JAMA 316 (22) (2016) 2402--2410, https://doi.org/10.1001/jama.2016.17216.}. In this case, numerous ophthalmologists were assigned to the project and asked to assess retrospectively, on a vast collection of actual retinal fundus images from past patients, whether disease was present and how severe it was; these assessments were employed as the training data set. Similar research has been conducted for other diseases and organs as well, demonstrating that, in certain image-classification tasks, diagnostic AI can achieve performance comparable to that of human medical specialists\footnote{A. Esteva, B. Kuprel, R.A. Novoa, et al., Dermatologist-level classification of skin cancer with deep neural networks, Nature 542 (2017) 115--118, https://doi.org/10.1038/nature21056.}.

Nevertheless, building a vast training data set retrospectively with physicians' cooperation, in order to improve diagnostic accuracy, demands considerable effort and can become a bottleneck in development. In recent years, therefore, approaches that draw on data generated during physicians' actual diagnostic processes have been attracting attention. As a typical example, a study can be cited in which a Diagnostic AI for detecting several types of cancer has been developed by using, as training data, digital images paired with the diagnoses reported in anatomical pathology laboratory information systems and electronic health record systems\footnote{G. Campanella, M.G. Hanna, L. Geneslaw, et al., Clinical-grade computational pathology using weakly supervised deep learning on whole slide images, Nat. Med. 25 (2019) 1301--1309, https://doi.org/10.1038/s41591-019-0508-1.}.

Unlike diagnostic AI, surgical AI requires actuators to translate its outputs into physical action. Because limitations in actuator technology may constrain the substitution of surgical tasks, whereas diagnostic AI is not subject to the same physical constraint, the risk of labour displacement through market dissemination may materialise more readily in the latter case.

\subsection{Techniques for Digitising and Reproducing Human Physical Traits}

Unlike the skills discussed above, which humans acquire through experience or learning, the physical traits that humans possess innately---such as appearance and voice---can likewise be learned by AI. The techniques for developing this kind of AI have increasingly come into practical use alongside the advancement of generative AI.

AI systems that replicate an individual's voice provide a paradigmatic example. TTS technology has long enabled the generation of natural-sounding speech from written text\footnote{A. van den Oord, S. Dieleman, H. Zen, et al., WaveNet: a generative model for raw audio, arXiv:1609.03499 (2016); J. Shen, R. Pang, R.J. Weiss, et al., Natural TTS synthesis by conditioning WaveNet on mel spectrogram predictions, in: 2018 IEEE International Conference on Acoustics, Speech and Signal Processing (ICASSP), IEEE, 2018, pp. 4779--4783, https://doi.org/10.1109/ICASSP.2018.8461368.}. Whereas earlier approaches to replicating a particular individual's voice generally required large quantities of voice data, generative AI can now achieve voice replication by fine-tuning a general-purpose model on a small dataset\footnote{S.O. Arik, J. Chen, K. Peng, W. Ping, Y. Zhou, Neural voice cloning with a few samples, Adv. Neural Inf. Process. Syst. 31 (2018) 10019--10029; Y. Jia, Y. Zhang, R.J. Weiss, et al., Transfer learning from speaker verification to multispeaker text-to-speech synthesis, Adv. Neural Inf. Process. Syst. 31 (2018) 4480--4490.} or, in some systems, by conditioning such a model on a short voice sample without fine-tuning\footnote{S. Chen, C. Wang, Y. Wu, et al., Neural codec language models are zero-shot text to speech synthesizers, IEEE Trans. Audio Speech Lang. Process. 33 (2025) 705--718, https://doi.org/10.1109/TASLPRO.2025.3530270; S. Chen, S. Liu, L. Zhou, et al., VALL-E 2: neural codec language models are human parity zero-shot text to speech synthesizers, arXiv:2406.05370 (2024).}. Related generative techniques can also reproduce an individual's appearance in videos that make the individual appear to be speaking\footnote{Y. Mirsky, W. Lee, The creation and detection of deepfakes: a survey, ACM Comput. Surv. 54 (1) (2021) Article 7, https://doi.org/10.1145/3425780.}.

The AI models produced in this way, or their outputs, are distinctive in that---when compared with the aforementioned cases in which the skills are at issue---their character as a reproduction of a specific individual tends to be foregrounded, even though they are built on a general-purpose model. Moreover, the fact that the physical traits making this possible are ones that the specific individual innately possesses---in contrast to the aforementioned examples of skills, which concern abilities acquired later through experience or learning---should likewise be borne in mind when building the legal framework in this article.

\section{Typical Cases Subject to Legal Analysis: Focusing on the Process of Acquiring Workers' Skills and Physical Traits}

This section identifies two categories of cases relevant to the legal analysis that follows, drawing where necessary on the technologies described in Section 2.

\subsection{Categories of Workers' Skills through Off-JT or OJT}

The first case concerns skilled workers who acquired their skills not through their current work. Data reflecting these skills are collected in order to train well-functioning AI models, which may enable employers to carry out their economic activities more effectively without the workers themselves, as illustrated by the ``surgical AI'' and ``Diagnostic AI'' examined in Section 2.

In this case, the skills that form the object of the data to be collected for AI training were acquired through off-the-job training (hereinafter ``Off-JT'')---that is, outside the course of actually performing the work. What this fact signifies is that the acquisition of these skills is not recognised as the performance of duties under the employment contract with the present employer, but rather falls outside it, in the same way as skills acquired, for example, at school or in previous jobs. Accordingly, the cost of acquiring such skills is normally borne by the workers themselves rather than by the employer---who does not even bear part of that cost in the form of wages---and such skills therefore cannot be regarded as the product of the employer's investment.

By contrast, employers may seek to train AI using data reflecting skills that workers develop through vocational training, specially arranged training, or guidance in their daily work (on-the-job training, or ``OJT''). Such skills are acquired in the performance of workers' duties under their employment contracts\footnote{K. Hamaguchi, What is `job-based employment' (job-gata koyō)?, Jpn. Labor Issues 8 (49) (2024) 5--7, https://www.jil.go.jp/english/jli/documents/2024/049-02.pdf (accessed 15 September 2026); K. Sugeno, Japanese Labor Law, trans. L. Kanowitz, University of Washington Press/University of Tokyo Press, 1992, pp. 65--67.}, and OJT plays a central role in human resource development in many Japanese companies, particularly under an employment model that recruits workers on the basis of their potential and develops their skills internally\footnote{T.A. Hanami, et al., Labour Law in Japan, 3rd ed., Kluwer Law International, 2025, p. 49; Č. Pejović, The Japanese employment system in the 21st century: under reconstruction, J. Jpn. Law 21 (42) (2016) 233--264; Hamaguchi (n 28), pp. 5--7; Sugeno (n 28), pp. 65, 67, 367.}. Although especially prominent in Japan, in-house skill formation is also found in internal labour markets outside Japan\footnote{P.B. Doeringer, M.J. Piore, Internal Labor Markets and Manpower Analysis, D.C. Heath, 1971.}, including at companies such as IBM\footnote{F. Qin, T.A. Kochan, The Learning System at IBM: A Case Study, MIT Sloan School of Management, 2020.}, and is particularly suited to the development of firm-specific skills\footnote{G.S. Becker, Human Capital: A Theoretical and Empirical Analysis, with Special Reference to Education, University of Chicago Press, 1964; K. Koike, T. Inoki (Eds.), Skill Formation in Japan and Southeast Asia, University of Tokyo Press, 1990.}.

In OJT, employers bear wage costs during training and may also fund specially arranged training opportunities, thereby investing in workers' future productivity\footnote{J.M. Barron, D.A. Black, M.A. Loewenstein, Job matching and on-the-job training, J. Labor Econ. 7 (1) (1989) 1--19, https://doi.org/10.1086/298196.}. Such investment is facilitated by long-term employment practices, as exemplified by Japan\footnote{T. Kusano, Changes in the employment system over the course of history, JILPT Research Eye (2018), https://www.jil.go.jp/english/researcheye/bn/RE028.html (accessed 15 September 2026).}, and the skills acquired through OJT may therefore be regarded as resulting partly from the employer's investment. Nevertheless, unlike installing software on a machine, skill formation also requires the worker's mental and physical engagement\footnote{Sugeno (n 28), pp. 65--66; M. Tsuchida, Rōdō Keiyaku-hō {[}Contract of Employment Law{]}, 3rd ed., Yuhikaku, 2024, pp. 7--9, 131, 146 (in Japanese).}.

As described above, the skills targeted for AI training can, when their acquisition process is examined, be divided into those that can be regarded as the product of the employer's investment---because the employer bears the cost of acquiring them---and those that cannot.

\subsection{Workers' Innate Physical Traits which have Economic Value: Contrasting Category with Skills}

Employers may collect data concerning workers' physical traits which are, unlike the above-mentioned skills, basically innate. For instance, in the context of the human voice, the relevant workers possess innate traits such as their voices, which may constitute an essential element in the performance of their contractual obligations. That is, it is the case where employers make use of their workers' traits to conduct their business activities. Typical examples of this would be stage actors employed by theatrical companies and TV newsreaders.

It should be noted that such traits may, depending on the circumstances of the individual case, be characterised either as the result of the employer's investment or as attributes that are essentially innate to the worker. Even where workers possess certain innate traits, employers may invest in developing the abilities through which those traits are used, for example by providing training or opportunities to gain practical experience in the workplace. Where the worker's innate traits alone are not sufficient for the employer's business purposes, and their economic value is substantially enhanced through such training or experience, the resulting abilities may be regarded as a product of the employer's investment. Conversely, where the worker's innate traits are already sufficient for the relevant work, and the employer's training does not alter the fact that the worker's economic value is mainly derived from those innate traits, such traits are less likely to be regarded as the result of the employer's investment. Unlike skills acquired through OJT, the physical traits considered here are innate, and their inherent economic value must therefore be taken into account when assessing the extent of the employer's contribution.

The classifications developed in Sections 2 and 3 provide the factual basis for the matrices examined below. The process through which the relevant skills or traits acquired economic value informs Matrix 1, while the degree of worker cooperation required for data collection and the technological substitutability of the relevant task inform the two axes of Matrix 2.

\section{A Legal Framework for Reconciling the Interests of Workers and Employers in Relation to Skills and Physical Traits}

On the basis of the types of technologies and cases identified above, this section seeks to construct a legal framework for reconciling the interests of workers and employers in relation to workers' skills and physical traits, drawing on insights derived from Japanese law.

\subsection{Overview of the Japanese Labour Law Framework in Light of a Typical Legal Dispute}

It is useful, at the outset, to identify a typical legal dispute arising from the use of workers' skills and physical traits for AI training, and to clarify the relevant framework of Japanese labour law by reference to this paradigmatic example.

This article assumes the existence of a labour contract between a worker who possesses the relevant skills and physical traits and an employer who seeks to use them for AI training. Such a contract is characterised by an exchange between, on the one hand, the worker's duty to perform work faithfully under the employer's direction and control and, on the other, the employer's duty to pay wages as remuneration for that work. As this exchange indicates, the employer has a contractual right to direct the worker in the performance of their work. A labour contract has an open-ended character in this respect. Not only may the content of the worker's obligation to work remain unspecified at the time the contract is concluded; even where the worker's duties are expressly agreed, they are ordinarily stated only in categorical or general terms, such as by reference to a category of work or a general job description, and do not prescribe precisely how the worker is to perform their day-to-day work. The specific content of the worker's obligation to work is therefore concretised only through the employer's exercise of its right to direct. This feature is generally described as the heteronomous---or other-determined---character (Fremdbestimmung) of the labour contract\footnote{Hanami et al. (n 29), p. 91; Tsuchida (n 35), pp. 7--9, 131, 146. This characteristic is not limited to Japanese law: G. Davidov, A theory of the contract of employment, Ind. Law J. (2025) dwaf031, https://doi.org/10.1093/indlaw/dwaf031.}. An employer's direction is accordingly understood not merely as a factual act but as a juridical act that determines the specific content of the worker's private-law obligation to work\footnote{M. Tsuchida, Rōmu Shikiken no Gendai-teki Tenkai: Rōdō Keiyaku ni okeru Ippōteki Kettei to Gōi Kettei tono Sōkoku {[}Contemporary Developments in the Employer's Right to Direct Work: The Conflict between Unilateral and Consensual Decision-Making in Employment Contracts{]}, Shinzansha, 1999, pp. 228 et seq., 238 et seq. (in Japanese).}.

Against this background, the analysis proceeds in two stages. First, at the stage at which the right arises, it examines whether the employer's right to direct the worker extends to requiring the worker to cooperate in the acquisition of data concerning their skills and traits for the purpose of AI training. Under general principles of contract law, if such a direction falls outside the scope of the authority conferred on the employer by the labour contract, the worker is not bound by it and is entitled to refuse to comply with it\footnote{Hanami et al. (n 29), p. 92.}. The further question is whether this formal protection is practically effective. Second, at the stage at which the right is exercised, the analysis asks whether, assuming that the employer has such authority, its exercise is lawful or, more specifically, constitutes an abuse of rights.

\subsection{Legal Protection of the Worker at the Stage at Which the Right Arises}

A contract constitutes a legal basis for creating rights and obligations under private law\footnote{H. Oda, Japanese Law, 4th ed., Oxford University Press, 2021, p. 162; H. Nakata, Keiyaku-hō {[}Contract Law{]}, new ed., Yuhikaku, 2021, p. 2 (in Japanese).}. As to how its content is to be determined, Article 521(2) of the Japanese Civil Code provides that ``Parties to a contract may freely decide the terms of the contract, subject to the restrictions prescribed by laws and regulations''; in principle, therefore, the matter is left to the freedom of the contracting parties. Here, the content of the contract is fixed by the consent or agreement between the parties --- that is, by the meeting of one party's offer and the other party's acceptance (see Article 522 of the Civil Code). The same is confirmed in the context of the labour contract (Article 6 of the Labor Contracts Act).

In the case of labour contracts, however, there is a practical need to process a large number of contracts collectively. For this reason, the main text of Article 7 of the Labor Contracts Act provides that ``If a Worker and an Employer conclude a labour contract, and the Employer has informed the Worker of the rules of employment (``shūgyō kisoku'' in Japanese) that provide for reasonable working conditions, the contents of the labour contract are to be based on the working conditions provided by such rules of employment''. While it is a precondition that two requirements be satisfied --- namely, that the content possess reasonableness and that information be provided to the worker --- the provision permits the employer to determine the content of the labour contract unilaterally (that is, without obtaining the consent of each individual employee), by means of the ``rules of employment'', a body of clauses drawn up by the employer that resemble standardised terms of contract.

In addition, because workers are, as a rule, inferior to employers in their capacity to obtain information and in their bargaining power, they are permitted --- in order to secure their protection --- to organise trade unions and to conduct contractual negotiations backed by the exercise of collective strength, such as strikes (Article 28 of the Constitution of Japan). Article 16 of the Labour Union Act provides that ``Any part of an individual labour contract that contravenes the standards concerning working conditions and other matters relating to the treatment of workers provided in the collective agreement (``rōdō kyōyaku'' in Japanese) will be void. In such a case, the invalidated part of the individual labour contract is to be governed by those standards''. Accordingly, a collective agreement concluded between a trade union and an employer determines the content of the labour contracts of all union members --- even where an individual has not, as a matter of personal will, assented to it --- provided that it has been concluded through a collective decision-making process such as majority vote.

Under Japanese law, labour-contract terms may derive from collective agreements, individual agreements and rules of employment. Collective agreements prevail over both, while individual agreements may prevail over rules of employment to the extent legally permissible, subject to the minimum-standard effect of those rules. Employers' broad managerial authority commonly rests on comprehensive provisions in the rules of employment, although the binding force of such provisions depends on their reasonableness. Even where such provisions are binding, that authority may be limited by an individual agreement specifying the worker's duties or category of work.

Accordingly, where contractually grounded, an employer may in principle direct workers to cooperate in data collection for AI training, unless a specific agreement limits that authority. On this basis, workers' interest in not being learned by AI may be protected in the following three situations, subject to the qualifications discussed below.

First, where an employee has acquired distinctive and exceptional skills, that employee enjoys greater bargaining power than an ordinary employee, so that an individual agreement may be concluded to the effect that the employee is entitled to refuse data collection. In that event, the application of any comprehensive clause for direction in the rules of employment is displaced, with the result that the individual agreement protects workers' interest in not being learned by AI. However, because the employer ordinarily enjoys greater bargaining power than the worker in the employment contract, the room for such autonomous, negotiation-based protection of interests is likely to be limited.

Second, where a job description has been established that exhaustively defines the jobs the employee is to perform, and where it has been positively agreed that the employee is under no obligation to undertake any job not set out therein, the workers' interest in not being learned by AI will likewise be protected if that description does not extend to cooperation with data collection. Not every job description, however, exhaustively enumerates each individual task; some do no more than set out, at a certain level of abstraction, the responsibilities attaching to a given job title\footnote{Hanami et al. (n 29), p. 93; H.A. Berkers, What Do You Do and Who Do You Think You Are? Activities Speak Louder than Words, PhD thesis, University of Amsterdam, 2019, ch. 2, p. 21.}. Given that heteronomy --- the heteronomous (fremdbestimmt) character --- is an essential feature of the employment contract\footnote{Davidov (n 36).}, it is entirely conceivable that such protection will not, in practice, be realised.

Third, as regards employees other than the small number of distinctively and exceptionally skilled employees considered under ``First'' above --- that is, employees whose data would be subject to collection as training data for fine-tuning --- the question is better framed as whether the interest is protected in the context of building a general-purpose model trained on large volumes of data drawn from many individuals. Even if a single, ordinary employee were individually to request that their own data be removed from the training dataset for such a general-purpose model, the performance that the model is required to attain would still be secured by the data of the many other employees --- that is, the exclusion of one person's data would have no material impact; in practice, therefore, it is difficult to envisage a legal dispute of this kind arising at the level of the individual employment relationship.

Where the question of the interest should be recognised at the level of the collective relationship, by contrast, it entails the data of a large number of employees becoming unavailable for training all at once, so that a substantial deterioration in the performance of the general-purpose trained model is to be anticipated. Where a trade union asserts, through collective bargaining, that data concerning employees' skills and physical traits should not be used for AI training, and where --- following industrial action such as a strike --- this position is accepted by the employer so that a collective agreement is ultimately concluded, then, by virtue of the rule in Article 16 of the Labor Union Act referred to above, the outcome of the bargaining becomes a term of the individual employment contracts of the many employees concerned; accordingly, workers' interest in not being learned by AI is protected even for ordinary employees who possess no distinctive skills or traits.

Collective protection may be stronger where unions are organised by industry or occupation. Under Japan's enterprise-based union structure, however, data reflecting comparable skills and traits---except, potentially, firm-specific skills---may be obtained from workers at other firms, and AI models trained on such data may become widely available on the market. Moreover, restrictions demanded by a union may weaken the competitiveness of the employer of its members and thereby increase the risk of redundancy. Collective protection is therefore structurally limited.

A further and more fundamental issue arises outside the situations considered above. Where AI training uses data accumulated through a worker's ordinary performance of their duties without requiring their active cooperation, the work may initially appear to be no more than ordinary work contemplated by the employment contract. The protective mechanisms discussed above may therefore appear inapplicable, since the employer gives no express direction to collect data for AI training. Nevertheless, using data generated through the worker's labour as training data for AI goes beyond the ordinary use of the outputs of that labour. An employer may, for instance, continue to use outputs produced through a worker's labour even after the employment relationship has ended. This entitlement, however, should not extend to using those outputs as training data for the purpose of reproducing the skills and traits from which they were generated. Under the ``general employment principle,'' wages constitute remuneration for the economically valuable outputs produced by workers, and employers are therefore entitled to use those outputs for ordinary business purposes without paying additional compensation\footnote{M. Tsuchida, Shokumu Hatsumei, Shokumu Chosaku to Rōdōhō no Kiritsu {[}Employee Inventions, Works Made for Hire, and Labour-Law Regulation: A Study of the Intersection between Labour Law and Intellectual Property Law{]}, J. Labor Law 132 (2019) 54 (in Japanese); H. Yokoyama, Shokumujō Sakusei sareru Sōsakubutsu no Kenri no Kizoku ni tsuite {[}On the Allocation of Rights in Creative Works Created in the Course of Employment{]}, Annu. Ind. Prop. Law 39 (2015) 186 (in Japanese).}. Although this principle justifies the employer's entitlement to the outputs of labour on the basis of the payment of wages, it does not justify the employer's continuing commercial exploitation---and derivation of profit from---the skills and traits that constitute the source from which those outputs are produced, including, for example, after the worker has left the organisation. Nor does the principle, in itself, confer upon the employer the authority to use those outputs in AI training to reproduce the skills and traits underlying them.

In such circumstances, where the employer is aware, or can reasonably foresee, that work logs accumulated through the worker's ordinary performance of their duties may subsequently be used for AI training, the employer may be regarded as having required the worker, through the exercise of managerial authority, to perform their duties under arrangements that generated data available for that purpose\footnote{Conversely, where such use was neither contemplated nor reasonably foreseeable at the time the work was performed, it would be difficult to characterise the subsequent repurposing of work logs as training data as an exercise of managerial authority. Nevertheless, the employer's authority to manage equipment under its control does not necessarily extend to repurposing work logs obtained through that equipment for the distinct purpose of AI training. Where, at the time of the repurposing, the employer could reasonably foresee that the worker might suffer disadvantages arising from AI-enabled labour substitution, the repurposing should instead be treated as an independent act potentially constituting a tort, and the availability of injunctive relief in tort should be considered; see infra note 52.}. Work performed under such arrangements should not be characterised merely as ordinary work contemplated by the employment contract. Rather, the direction to perform the work should be understood as also requiring the worker to cooperate in the generation and collection of data for AI training.

It must therefore be concluded that, in the absence of a contractual basis for requiring such acquiescence, the employer is not entitled to exercise its power in this manner. Data may be repurposed for AI training without the worker being informed that such repurposing is taking place. The foregoing analysis does not, however, depend on whether the worker was actually aware of the repurposing at the time it occurred. Where there is no legal basis either for the repurposing itself or for requiring the worker to acquiesce in it, the worker should be entitled to challenge the lawfulness of the repurposing ex post in legal proceedings in particular once they become aware of any disadvantage arising from the subsequent development and commercial deployment of the AI system.

An employer may therefore direct a worker to cooperate in data collection for AI training only where the direction has a contractual basis; absent such a basis, the worker is under no obligation to comply. This provides a partial answer to RQ1: in the absence of a statutory duty to cooperate, workers' interest in not being learned by AI is protected to the extent that an employer cannot require conduct falling outside their contractual obligations. Because the open-ended nature of labour contracts allows such a contractual basis to be recognised relatively broadly, however, this protection remains limited.

\subsection{Legal Protection of the Worker at the Stage at Which the Right Is Exercised}

Assuming that the employer has contractual authority to issue such a direction, the next question is whether the exercise of that authority constitutes an abuse of rights. In this respect, article 3(5) of the Labor Contracts Act provides that ``When exercising their rights under a labor contract, a Worker and an Employer must not abuse such right'', and can therefore function to prohibit the employer from exercising its rights for AI-training purposes in an abusive manner.

However, the question here is what kinds or degrees of exercise of those rights would constitute an abuse of rights, and this question is difficult to interpret and clarify on the basis of the wording of Article 3 (5) of the Labor Contracts Act, which uses abstract language as cited above. Accordingly, in order to determine whether employers' interest in training AI by using data concerning their workers' skills and physical traits is to be protected --- and, conversely, whether workers' interest in not being learned by AI is to be denied --- a legal-interpretive analysis concretising the criteria for finding abuse becomes necessary. This matter is reserved for examination in a separate section, below.

\clearpage
\section{Legitimacy of the Data Collection in Light of Substantive Assessment of Abuse of Rights}

\subsection{Introduction to the Two Types of Matrices and Brief Answer to RQ1}

To address this issue, this article introduces two matrices (Figure 2). Matrix 1 plots the degree of the employer's investment in the acquisition or development of the relevant skills and traits against the worker's contribution. Matrix 2 plots the degree of worker cooperation required for data collection against the seriousness of the disadvantage resulting from being learned by AI. These matrices build on the classifications developed in Sections 2 and 3: the processes through which skills and traits acquire economic value inform Matrix 1, while the degree of worker cooperation and the technological substitutability of the relevant task inform the two axes of Matrix 2.

\begin{figure}[H]
\centering
\includegraphics[width=\linewidth]{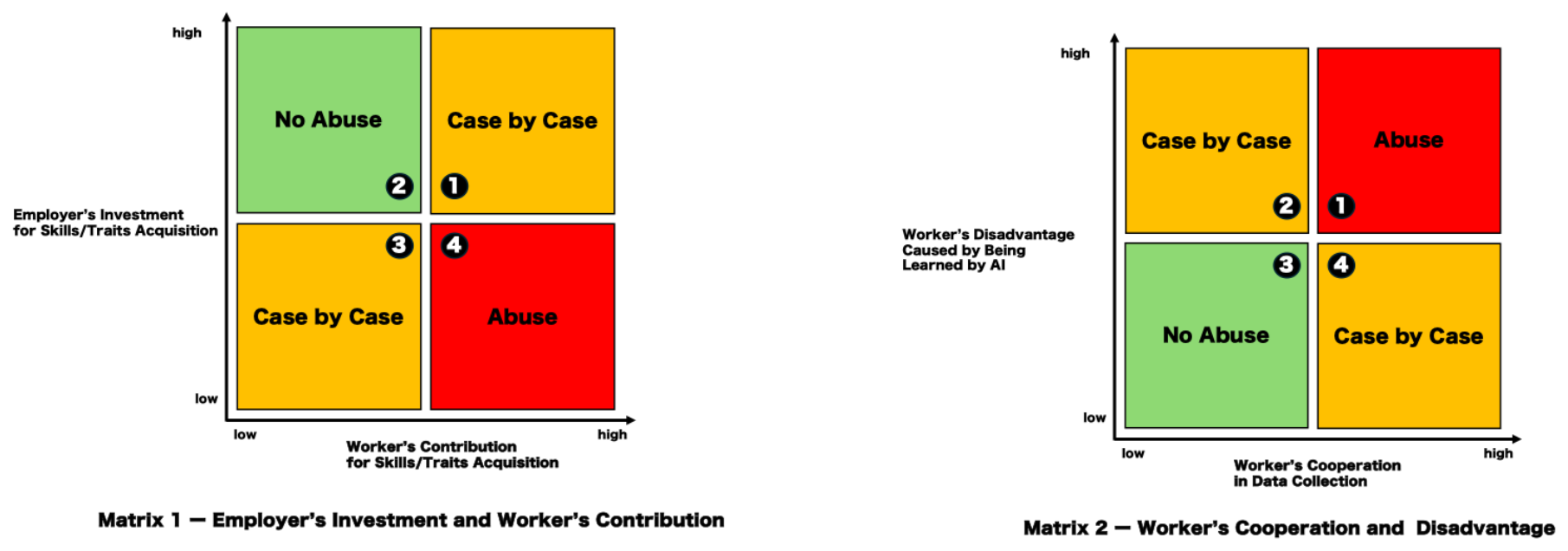}
\caption{Two Matrices}
\label{fig:2}
\end{figure}

Together, the two matrices structure the abuse-of-rights assessment applicable to an employer's direction that workers cooperate in data collection for AI training. Matrix 1 provides the primary assessment, while Matrix 2 supplements it, particularly where the balance between the employer's investment and the worker's contribution does not yield a clear conclusion. They thereby provide the framework for answering RQ1. The remedies relevant to RQ2 are considered separately in Section 6.

\subsection{Matrix 1: Employers' Investment and Workers' Contribution}

Matrix 1 compares the employer's investment in the acquisition or development of the relevant skills with the worker's contribution, in order to assess whether requiring the worker to provide data reflecting the economic value embodied in those skills for AI training constitutes an abuse of rights. It therefore provides the primary framework for that assessment.

Where the employer's investment substantially outweighs the worker's contribution, the skills may be regarded, without disregarding the worker's contribution, as substantially attributable to that investment. The employer's use of the economic value embodied in those skills is then more readily justified, making a direction requiring the worker to cooperate in digitising them less likely to constitute an abuse of rights, as illustrated by the second quadrant of Matrix 1.

By contrast, where the worker's contribution predominates over the employer's investment, the employer's use of the economic value embodied in the relevant skills is less readily justified. A direction requiring the worker to provide data reflecting those skills for AI training is therefore more likely to constitute an abuse of rights, as illustrated by the fourth quadrant of Matrix 1. Although the employer may have paid wages and contributed to the acquisition of those skills, workers ordinarily retain and use them after changing jobs without thereby incurring an obligation to make restitution to their former employer. Such payment and investment therefore do not ordinarily confer on the employer an exclusive entitlement to exploit the economic value embodied in those skills.

The mere fact that the employer paid wages while the worker acquired the skills does not therefore provide a sufficient justification for requiring the worker to make those skills available for the development of AI capable of reproducing or substituting for their labour\footnote{The fact that a subsequent employer may lack sufficient justification for requiring the worker to make those skills available for AI training, because that employer has made no comparable contribution to their acquisition or development, does not mean that the economic value embodied in those skills belongs exclusively to the worker. The skills may themselves have been developed substantially through investment by a former employer. It would therefore be misleading to characterise the worker as holding a proprietary or other freestanding right over the skills themselves. This is one reason why this article conceptualises the worker's legal interest as an ``interest in not being learned by AI'', rather than as a right over the skills concerned.}. If this reasoning applies even to skills acquired through OJT, it applies with still greater force to skills acquired through Off-JT insofar as the employer's financial or organisational contribution to that training was limited. In such cases, the worker's contribution carries greater relative weight, and the employer's direction will therefore often fall within the fourth quadrant.

Turning next to physical traits, the analysis may differ from that applicable to ordinary occupational skills where the traits are distinctive and possess substantial economic value in themselves. Even where the employer provides training opportunities through which those traits are refined in the performance of work under the labour contract, the innate characteristics of the worker may predominate over the employer's contribution to their development. Moreover, because physical traits are closely and inseparably connected with the worker's bodily and personal identity, this connection should ordinarily be given substantial weight unless the economically valuable abilities associated with those traits have been developed predominantly through the employer's investment. Where the worker's innate characteristics and personal connection to the traits predominate, the employer has a comparatively weak legitimate basis for requiring the worker to make the economic value embodied in those traits available for AI training. A direction requiring cooperation in collecting data representing those traits is therefore more readily assessed as an abuse of rights, as illustrated in the fourth quadrant of Matrix 1. Such cases are particularly likely to arise not in the development of a general-purpose model but in the creation of a fine-tuned model designed to reproduce the traits of a specific individual worker.

Conversely, where the worker's physical traits are not distinctively superior to those of others, and acquire economic value only through training opportunities provided by the employer, those traits should, in substantive terms, be regarded as attributable to the employer's investment\footnote{More specifically, although the physical traits themselves are still affiliated to the worker, the economically valuable abilities through which those traits are used may be substantially attributable to the employer's investment.}. In such cases, the worker's contribution is assessed as relatively limited in comparison with the employer's investment, and the employer's direction requiring cooperation in the collection of data concerning those traits should not be regarded as abusive, as illustrated in the second quadrant of Matrix 1. However, as noted above, given that physical traits are inherently connected to the worker's personal identity, it should be borne in mind that such a case should fall within this quadrant only where the employer's investment is so significant that it can be said to be indispensable for the physical traits in question to acquire economic value.

Where the employer's investment and the worker's contribution are either equally substantial (first quadrant) or equally limited (third quadrant), Matrix 1 yields no definitive conclusion. Such cases must therefore be assessed individually with the assistance of Matrix 2, as discussed below.

\subsection{Matrix 2: Workers' Cooperation and Their Disadvantage}

\subsubsection{General Considerations: Overview and Systematic Position}

In Matrix 2, in which the worker's cooperation in data collection and the disadvantage suffered by the worker are set against each other, it is straightforward to affirm the abusiveness of an employer's act that demands a high degree of worker cooperation in data collection where the resulting disadvantage to the worker is nevertheless considerable.

This framework rests on the structural limitations of worker consent. A worker's acceptance of the employer's managerial authority does not amount to consent to being compelled to help bring about serious harm to their own interests\footnote{Even where a worker has entered into an employment contract whose content includes engagement in work involving a risk of accident, this cannot be understood as the worker's consent to being injured in the course of that work. Rather, it has been recognised that the employer owes an ancillary duty of care for safety---that is, a duty to prevent such risks from materialising and, even where they do materialise, to minimise the illness or injury suffered by the worker---under Article 5 of the Labor Contracts Act in Japan. Workers are therefore entitled, on this legal basis, to claim damages and other remedies. Moreover, more fundamentally, given the disparity in bargaining power between workers and employers, there is room to assess such cooperation, in substance, as being compelled by the employer. See A. Wertheimer, Coercion, Princeton University Press, Princeton, 1987.}. Moreover, apparent consent to cooperate in data collection for AI training, even if given to retain employment and earn wages, may be affected by contractual incompleteness\footnote{O. Hart, Firms, Contracts, and Financial Structure, Oxford University Press, 1995.} and bounded rationality\footnote{H.A. Simon, A behavioral model of rational choice, Q. J. Econ. 69 (1) (1955) 99--118.}. Uncertainty concerning the capabilities, future uses and distribution of AI models, as well as their wider labour-market effects, may make it difficult to specify ex ante the scope of the worker's cooperation, the permissible uses of the resulting model and compensation commensurate with the potential disadvantage. The worker may likewise be unable to anticipate and evaluate all the ways in which the model may affect their interests. In view of these structural limitations, a court may decline to give full legal effect to the worker's apparent consent and may instead find that requiring such cooperation constitutes an abuse of rights\footnote{On the limits of giving legal effect to self-damaging choices, especially where voluntariness is compromised, see J. Feinberg, Harm to Self, Oxford University Press, 1986. On the permissibility of denying legal effect to seriously one-sided or exploitative arrangements notwithstanding apparent consent, see S.V. Shiffrin, Paternalism, unconscionability doctrine, and accommodation, Philos. Public Aff. 29 (3) (2000) 205--250.}.

Matrix 1 remains primary, while Matrix 2 plays a supplementary role, particularly in the first and third quadrants, where Matrix 1 yields no definitive conclusion. Because abuse of rights must be assessed in light of all the relevant circumstances, Matrix 2 may exceptionally support a finding of abuse even where Matrix 1 would otherwise support a finding of no abuse, if the worker faces exceptionally severe disadvantage and is compelled to provide excessive cooperation. The relationship between the two matrices is, however, asymmetrical. Where Matrix 1 indicates that the employer's investment is limited while the worker's contribution is substantial, its finding of abuse should not be reversed merely because Matrix 2 indicates that the disadvantage to the worker and the degree of cooperation required are both limited. To allow such a reversal would permit the relative mildness of the means employed to negate a finding of abuse even where the employer lacks a substantive justification for appropriating the economic value embodied in the worker's skills or traits.

\subsubsection{A Detailed Examination of Each Analytical Axis}

Matrix 2 applies the two technological factors identified in Section 2: the potential of AI to substitute for workers and the degree of worker cooperation required for data collection.

The first axis concerns the seriousness of the prospective disadvantage to workers. The greater the potential of an AI system to substitute for workers, the more serious the resulting disadvantage is likely to be, including loss of employment and diminished competitiveness in the labour market. As explained in Section 2, diagnostic AI may have greater potential for labour substitution than surgical AI because it does not depend on an actuator to translate its outputs into physical action. The substitution risk may also be greater where a model is designed specifically to replicate workers' skills or performance, particularly where it is intended for widespread commercial distribution rather than solely for the employer's internal use. Where the prospective disadvantage is substantial, the case falls within either the first or the second quadrant of Matrix 2, depending on the degree of worker cooperation required.

The second axis concerns the extent to which workers must actively cooperate in collecting data relating to their skills and traits. The degree of cooperation is relatively low where data generated and accumulated in the ordinary course of work are subsequently repurposed for AI training. By contrast, it is relatively high where workers must perform tasks specifically for collecting training data in a dedicated environment. This distinction corresponds to the two forms of data collection examined in Section 2: the repurposing of data generated through ordinary work and purpose-specific data collection requiring workers' active cooperation.

Where both the prospective disadvantage and the degree of active cooperation are substantial, a finding that the employer's direction constitutes an abuse of rights is more likely, as illustrated by the first quadrant. Conversely, where both factors are limited, a finding of abuse is less likely, as illustrated by the third quadrant. These outcomes represent general tendencies rather than definitive legal conclusions, and the ultimate assessment must take account of all the circumstances of the individual case.

Where one factor is substantial but the other is limited, Matrix 2 yields no presumptive conclusion. The assessment must instead take account of other relevant circumstances, including the employer's interests, the necessity of the data collection, the availability of less harmful alternatives, the foreseeability of the disadvantage, and any compensation or protective measures provided to workers. This need for a context-sensitive assessment does not prevent Matrix 2 from fulfilling its purpose of identifying general tendencies in the abuse-of-rights analysis.

\subsection{Detailed Answer to RQ1}

RQ1 is therefore answered affirmatively, but subject to two conditions: a direction requiring a worker to cooperate in data collection for AI training must have a contractual basis and must not constitute an abuse of rights. If the direction lacks such a basis or constitutes an abuse of rights, the worker is under no obligation to comply.

Matrix 1 provides the primary assessment of the employer's substantive justification by comparing the employer's investment with the worker's contribution and, in the case of physical traits, by considering their connection with the worker's bodily and personal identity. Where the worker's contribution predominates, or where the relevant traits are closely connected with the worker's identity, the direction is more likely to constitute an abuse of rights, as illustrated by the fourth quadrant. Conversely, where the employer's investment predominates, the direction is less likely to be abusive, as illustrated by the second quadrant. Matrix 2 supplements this assessment by considering the degree of cooperation required from the worker and the seriousness of the prospective disadvantage. Matrix 2 assumes particular importance where Matrix 1 yields no clear conclusion. Its supplementary effect operates only in one direction: Matrix 2 may exceptionally support a finding of abuse where Matrix 1 would otherwise support a finding of no abuse, but it cannot ordinarily support the reverse conclusion.

Where an employer requires substantial cooperation in collecting data for AI training that is likely to cause the worker serious disadvantage, the direction is more likely to constitute an abuse of rights, as illustrated by the first quadrant of Matrix 2. Conversely, where both the degree of cooperation required and the prospective disadvantage are limited, the direction is, as a general rule, less likely to be abusive, as illustrated by the third quadrant. Cases falling within the second or fourth quadrant, in which only one of these factors is substantial, require a context-sensitive assessment of all the relevant circumstances, including the employer's legitimate interests, the necessity of the data collection, the availability of less harmful alternatives, the foreseeability of the disadvantage, and any compensation or protective measures provided to the worker.

In sum, the answer to RQ1 turns on whether the direction has a contractual basis and, if so, whether the exercise of that authority constitutes an abuse of rights in light of the two matrices.

\section{Legal Effects of Abusive Data Collection from Workers}

Against this background, this section addresses RQ2 by examining the remedies available where the employer's exercise of its managerial prerogative exceeds the limits identified under RQ1.

\subsection{Introduction of Typical Dispute and Legal Framework}

\subsubsection{Typical Dispute in Practice}

On the basis of the foregoing analysis, where the employer's exercise of its power of direction to require the worker to cooperate in the collection of their data for their intended use in AI training constitutes an abuse of rights, the relevant direction is void pursuant to Article 1(3) of the Civil Code. Before the data are collected, the worker may protect their interest in not being learned by AI \emph{ex ante} by refusing to comply with the employer's unlawful direction. In practice, however, the disparity in bargaining power between workers and employers may make such a refusal difficult. Relief will therefore more commonly be sought \emph{ex post}, after the worker's data has already been collected or used for AI training, through litigation alleging that the employer's exercise of its power constituted an abuse of rights.

\subsubsection{Legal Basis for Worker's Claim}

In such litigation, the worker may argue that the employer's direction was void as an abuse of rights. Because an employer's direction is a juridical act that gives specific content to the worker's contractual obligation to work, cooperation pursuant to a direction that is void as an abuse of rights\footnote{Oda (n 39), p. 124.} may constitute performance of the obligation purportedly specified by that direction\footnote{Tsuchida (n 37).}. Where the worker cooperated in data collection as the performance of that obligation, the employer received the worker's performance in the form of such cooperation. Article 121-2(1) of the Civil Code may therefore require the employer to restore the worker to the original state had the worker not cooperated pursuant to the void direction\footnote{An abuse of rights may also constitute a tort under Article 709 of the Civil Code (Oda (n 39), pp. 208--209). That route, however, does not provide a legal basis for the restoration considered in this article. Article 723 permits a court, at the request of the victim, to order a person who has defamed another person to take appropriate measures to restore the victim's reputation, either in lieu of or in addition to damages. Its application is therefore confined to defamation and does not extend to the unlearning considered here. Although an injunction may also be granted exceptionally as a remedy for a tort, such an injunction is distinct from the claim identified in this article, namely a claim for restoration after the worker's data have already been used for training. Accordingly, neither Article 723 nor a tort-based injunction provides the legal basis for the unlearning claim considered here.}. In the present context, this raises the question of what measures must be taken with respect to the data already collected and any AI model trained or used on the basis of those data. Whether restoration requires unlearning and, if so, the extent of the unlearning required are examined below.

\subsubsection{Limitation arising from the impossibility of restoration}

\paragraph{Introductory Remarks on Legal Framework}

However, restoration to the original state may not always be possible for physical, technological, economic, or other reasons. Article 412-2(1) of the Civil Code addresses such cases. It provides that ``if the performance of an obligation is impossible in light of the contract or other sources of claims and common sense trading practices in the transaction, the obligee may not request the performance of the obligation'', thereby limiting the availability of restoration to the original state under Article 121-2(1)\footnote{K. Yamamoto, Minpō Kōgi I: Sōsoku {[}Lectures on Civil Law I: General Provisions{]}, 4th ed., Yuhikaku, 2026, pp. 441--442; K. Tanaka, Daishō Seikyūken to Rikō Funō {[}The Claim to Substitute Benefits and Impossibility of Performance{]}, Shinzansha, 2018, pp. 427--429 (in Japanese); Oda (n 39), pp. 146--147.}. The key concept here is ``impossibility of performance''. This encompasses not only physical impossibility but also impossibility assessed by reference to prevailing social standards, including impossibility arising from economic considerations\footnote{M. Fujiwara, in: A. Kubota (Ed.), Shin chūshaku minpō (15): Saiken (8) {[}New Commentary on the Civil Code, vol. 15: Obligations (8){]}, 2nd ed., Yuhikaku, 2024, p. 112 (in Japanese). This position, which had traditionally represented the prevailing academic view (S. Wagatsuma, Minpō Kōgi IV: Shintei Saiken Sōron {[}Lectures on Civil Law IV: General Theory of Obligations, rev. ed.{]}, Iwanami Shoten, 1964, pp. 143--144), was codified as part of the 2017 amendments to the Civil Code.}. More specifically, where the burden that performance of the duty of restoration would impose on the debtor is grossly disproportionate to the resulting benefit to the creditor, this duty should be regarded as impossible to perform and replaced by monetary payment, rather than enforced at an excessive cost to the debtor\footnote{Y. Shiomi, in: T. Isomura (Ed.), Shin chūshaku minpō (8): Saiken (1) {[}New Commentary on the Civil Code of Japan, vol. 8: Obligations (1){]}, Yuhikaku, 2022, p. 264 (in Japanese).}. Accordingly, where it is impossible for the employer to perform its obligation to restore the worker to the original state for such economic reasons, the worker may not demand performance of that obligation in the context of AI training.

In such a case, the creditor may instead claim for restitution in value. Although not expressly provided for by statute, restitution in value is understood to be inherent in the claim for restoration itself, rather than constituting damages for non-performance: it serves as a monetary substitute for a claim requiring the debtor to restore the original state\footnote{T. Saito, in: T. Sakuma (Ed.), Shin chūshaku minpō (3): Sōsoku (3) {[}New Commentary on the Civil Code of Japan, vol. 3: General Provisions (3){]}, Yuhikaku, 2026, p. 321 (in Japanese).}. In addition, if restitution in value does not fully cover the loss suffered by the creditor, the creditor may claim damages for the remaining loss under Article 415(1) and (2)(i), as preserved by Article 412-2(2).

\paragraph{Applying the Legal Framework to the Context of AI training}

Where a worker's data have been collected or used pursuant to a direction that is void as an abuse of rights, the employer must, in principle, restore the position that existed before the worker performed the obligation purportedly specified by that direction. Where such restoration is impossible under the applicable legal standard---whether because it is physically or technologically impossible or because it would require cost and effort grossly disproportionate to the interest served by restoration---restitution of value may exceptionally suffice. Determining whether performance is impossible therefore requires the state to be restored to be identified first.

In the context of AI training, where the worker's data have already been incorporated into a trained model, restoration may require the removal of their legally relevant influence on that model. Where the worker's data were used to train a general-purpose model, that influence must be addressed within the general-purpose model itself. By contrast, where the data were used only to fine-tune a base model that had not itself been trained on those data, no measure is required in relation to the base model; restoration concerns only the fine-tuned model.

The central questions are therefore what constitutes sufficient removal of the data's legally relevant influence and whether that removal is technically and economically feasible. These questions are examined below.

\subsection{Impossibility of Performance of the Obligation to Restore the Original State in the Context of Large-Scale AI Models}

\subsubsection{Technological Review and Evaluation for Impossibility of Restoration}

Three technical measures may be considered for removing the influence of specified training data from an AI model and thereby achieving restoration.

The first is deletion of the trained model. This is a method of deleting the trained model itself, and may be regarded as the optimal means of realising restoration where the trained model has been created by obtaining data from a single person. An example in which this measure would be effective may be found in voice-synthesis AI. A general-purpose large-scale model may first be trained on the voices of numerous individuals and then fine-tuned on the voice of a particular individual to produce a model capable of reproducing that individual's voice. In such a case, deleting the fine-tuned model may constitute an effective means of restoration. However, such examples are limited to cases in which an AI system is designed to reproduce a particular individual, and are unlikely to represent a widespread or typical use case.

The second method is to retrain the model using a newly prepared dataset that excludes the worker's data\footnote{In connection with this, it is possible that the data of the worker seeking restoration have not been used for AI learning in the first place. That is to say, looking at the practical process of AI learning, a trained model is created through the following process: the collection of data; the creation of a raw-data dataset; the creation of a training dataset to which pre-processing, such as the treatment of outliers, has been applied; and the actual training. Here, it is also to be envisaged that the data collected from the worker in question have been removed as outliers and are not contained in the training dataset in the first place. In such a case, since the same state as that which would result from retraining is brought about, it is understood that there is no room to make a claim for restoration to the original state at all. The employer is likely to raise this as a defence against the worker's claim for restoration to the original state; but for that defence to be upheld, it is considered necessary that data traceability is secured and that it be proved that the data to be deleted are not contained in the training dataset.}. Retraining is the most reliable method of removing the influence of those data and may be practicable where a fine-tuned model was trained on data from a relatively limited number of individuals. By contrast, retraining a model trained on data from many individuals---particularly a large-scale general-purpose model---solely to remove the influence of data from a small number of workers may require enormous time and expense and impose a substantial environmental burden. Depending on the scale, cost and restorative benefit, requiring retraining as a means of restoration may therefore be regarded as impossible under the applicable legal standard. In that event, the worker may seek damages in lieu of performance, but monetary relief may not prevent the underlying harm, such as the loss of occupational opportunities.

The third method is machine unlearning, which seeks to remove ex post the influence of specified training data without retraining the model from scratch, while preserving model utility. The following sections examine the technical characteristics of machine unlearning and whether the resulting removal of influence can satisfy the legal requirement of restoration to the original state. If so, machine unlearning may provide a means of restoration where full retraining would otherwise be regarded as impossible---particularly where a model has been trained on data from numerous individuals or where a large-scale general-purpose model is involved---thereby avoiding a remedial outcome limited to monetary compensation.

\subsubsection{Machine Unlearning as Restoration and the Limits of Performance}

\paragraph{The Strictest Conception of Machine Unlearning: Exact Unlearning}

This section first introduces the strictest definition of machine unlearning. Let \(D\) denote the original training dataset and let \(D_{f} \subset D\) denote the subset of training dataset requested to be forgotten. Let \(\mathcal{A}\) and \(\mathcal{U}\) denote randomised algorithms for training and for unlearning respectively.

The original model trained on \(D\) is denoted as \(M\) and represented as
\[M \sim \mathcal{A}(D),\]
where the notation \(\sim\) indicates that the trained model is sampled from the probability distribution induced by the randomised training algorithm \(\mathcal{A}\).

Retraining on the retained dataset \(D_{r}\ \left( = D \smallsetminus D_{f} \right)\) provides the reference distribution to define the situation of accomplishing machine unlearning. Let
\[M_{R}\sim \mathcal{A}\left( D \smallsetminus D_{f} \right)\]
denote an oracle model sampled from that reference distribution. Given the original model \(M\), let
\[M_{U}\sim \mathcal{U}\left( M,\ D_{f} \right)\]
denote the model produced by the unlearning procedure.

Ideally, machine unlearning aims to produce a model whose distribution coincides with that of an oracle model trained from scratch without the data to be forgotten. This strongest form of machine unlearning is referred to as exact machine unlearning and is defined as
\begin{equation}
{\forall S\subseteq \mathcal{M},\ \Pr}\left\lbrack M_{U} \in S \right\rbrack = \Pr\left\lbrack M_{R} \in S \right\rbrack.\tag{1}
\end{equation}

Here, \(\mathcal{M}\) denotes the space of all possible models, and \(S\) is an arbitrary measurable subset of \(\mathcal{M}\). Importantly, this condition requires equivalence in distribution at the level of the unlearned model; it does not require the unlearning procedure itself to retrain the model from scratch. Nevertheless, for generally trained large-scale models, no generally applicable exact unlearning method is currently available. Therefore, retraining without the forgetting target dataset remains the principal means of satisfying this condition.

This reliance on retraining poses a serious practical difficulty in the context of large-scale models. The development and training of such models have long been recognised as entailing not only substantial financial costs for developers but also broader societal costs arising from their considerable environmental impact, given the vast amounts of energy required. These costs have become still more pronounced with the emergence of large-scale generative AI models such as GPT and Claude, particularly more capable frontier models\footnote{B. Cottier, R. Rahman, L. Fattorini, N. Maslej, T. Besiroglu, D. Owen, The rising costs of training frontier AI models, arXiv:2405.21015 (2024); R. Schwartz, J. Dodge, N.A. Smith, O. Etzioni, Green AI, Commun. ACM 63 (12) (2020) 54--63, https://doi.org/10.1145/3381831.}.

\paragraph{A Conception of Machine Unlearning Informed by Differential Privacy}

To overcome these limitations, a relaxed conception of machine unlearning can be formulated based on the idea of statistical indistinguishability used in differential privacy. Rather than requiring the distribution of the unlearned model to coincide exactly with that of a model retrained without the forgetting target dataset, this conception requires the two model distributions to be statistically indistinguishable.

More formally, the unlearning algorithm is required to satisfy
\begin{equation}
\forall S\subseteq \mathcal{M},\Pr\left\lbrack \mathcal{U}\left( M,\ D_{f} \right) \in S \right\rbrack \leq e^{\epsilon}\Pr\left\lbrack \mathcal{A}\left( D \smallsetminus D_{f} \right) \in S \right\rbrack + \delta,\tag{2-1}
\end{equation}
and symmetrically,
\begin{equation}
\forall S\subseteq \mathcal{M},\Pr\left\lbrack \mathcal{A}\left( D \smallsetminus D_{f} \right) \in S \right\rbrack \leq e^{\epsilon}\Pr\left\lbrack \mathcal{U}\left( M,\ D_{f} \right) \in S \right\rbrack + \delta,\tag{2-2}
\end{equation}
where \(\epsilon\) and \(\delta\) are parameters that quantify the degree of statistical indistinguishability\footnote{See C. Guo, T. Goldstein, A. Hannun, L. van der Maaten, Certified data removal from machine learning models, Proc. Mach. Learn. Res. 119 (2020) 3832--3842, at pp. 3832--3833.}.

This definition relaxes the equality in distribution required by exact machine unlearning. Specifically, when \(\epsilon = \delta = 0\), the two model distributions coincide, and the definition reduces to exact machine unlearning.

A principal advantage of this conception is that the degree of statistical indistinguishability required for unlearning can be calibrated through \(\epsilon\) and \(\delta\). Here, \(\epsilon\) controls the multiplicative discrepancy between the probabilities assigned by the two model distributions to any measurable subset, whereas \(\delta\) permits a bounded additive deviation. Smaller values of these parameters impose a more stringent unlearning guarantee, with \(\epsilon = \delta = 0\) requiring equality in distribution. These parameters are not determined by the trained model itself. Rather, they specify the level of statistical indistinguishability required for unlearning to be regarded as achieved. Specifying these parameters does not itself establish that a particular unlearning procedure satisfies the corresponding guarantee.

\paragraph{A Behavioural Conception of Machine Unlearning}

The conceptions discussed above define machine unlearning by reference to the distribution of an oracle model trained without the forgetting target dataset. This provides a rigorous standard for determining whether unlearning has been achieved, but establishing such a distributional guarantee may be difficult for large-scale neural models. In practice, many approximate unlearning methods are therefore evaluated instead by examining the behaviour of the unlearned model: whether its performance on the data to be forgotten has been reduced to a random level, while its performance on the retained data has been preserved.

This suggests a less stringent, behavioural conception of machine unlearning. Rather than requiring the distribution of the unlearned model to coincide with, or be statistically indistinguishable from, that of an oracle model, this conception focuses on whether the unlearned model reproduces relevant aspects of the behaviour of the oracle model.

To formalise this conception, recall that \(M_{R}\sim \mathcal{A}\left( D \smallsetminus D_{f} \right)\) denotes the oracle model trained without the data to be forgotten. For a dataset \(D\), let \(\mathcal{L}_{D}(M)\) denote the loss of the model \(M\) on \(D\), a measure of how poorly the model's predictions match the expected outputs for those data, with lower values indicating better predictive performance. Behavioural unlearning is expressed as requiring
\begin{equation}
\left| \mathcal{L}_{D_{f}}\left( M_{U} \right) - \mathcal{L}_{D_{f}}\left( M_{R} \right) \right| \leq \tau_{f}\tag{3-1}
\end{equation}
and
\begin{equation}
\left| \mathcal{L}_{D_{r}}\left( M_{U} \right) - \mathcal{L}_{D_{r}}\left( M_{R} \right) \right| \leq \tau_{r}\tag{3-2}
\end{equation}
where \(\tau_{f}\) and \(\tau_{r}\) denote acceptable deviations from the behaviour of the oracle model on the data to be forgotten and the retained data, respectively. Smaller values of \(\tau_{f}\) and \(\tau_{r}\) therefore require the unlearned model to more closely reproduce the behaviour of the oracle model.

Unlike the distributional conceptions discussed above, these conditions do not require the unlearned model itself to be identical in distribution, or statistically indistinguishable, from the oracle model. They require only that the models exhibit sufficiently similar behaviour with respect to the specified loss functions. Thus, even where no formal distributional guarantee can be established, an unlearning procedure may satisfy this behavioural criterion if its performance on the data to be forgotten and the retained data sufficiently approximates that of the oracle model. Loss-based criteria provide one way of formalising behavioural similarity, but behavioural unlearning need not be defined exclusively in terms of loss. Other observable measures may also be used, depending on the behaviour that the unlearning procedure is intended to remove. For example, where the objective is to remove particular information from a model, the relevant criterion may be whether the model remains capable of reproducing that information in its outputs.

One common technique for pursuing such a behavioural objective is gradient ascent. Whereas ordinary model training updates the model parameters so as to minimise the loss on the training data, gradient ascent reverses the direction of this update with respect to the data to be forgotten. In its simplest form, the parameter update can be written as
\begin{equation}
\theta_{t + 1} \leftarrow \theta_{t} + \eta\nabla_{\theta_{t}}\mathcal{L}_{D_{f}}\left( \theta_{t} \right),\tag{4-1}
\end{equation}
where \(\theta_{t}\) denotes the model parameters at step \(t\) and \(\eta\) denotes the learning rate. Because the parameters are updated in the direction that increases the loss on \(D_{f}\), this procedure seeks to reduce the model's ability to reproduce the data to be forgotten. However, increasing the loss on \(D_{f}\) alone may also degrade the performance on the retained data. The gradient ascent objective can therefore be combined with an objective that preserves performance on the retained dataset \(D_{r}\). A simplified update incorporating both objectives can be written as
\begin{equation}
\theta_{t + 1} \leftarrow \theta_{t} + \eta\nabla_{\theta_{t}}\mathcal{L}_{D_{f}}\left( \theta_{t} \right) - \eta_{r}\nabla_{\theta_{t}}\mathcal{L}_{D_{r}}\left( \theta_{t} \right),\tag{4-2}
\end{equation}
where the first term increases the loss on the data to be forgotten, while the second term seeks to maintain performance on the retained data.

The gradient-ascent method represented by these two equations can thus be used to achieve the behavioural unlearning defined by Equations (3-1) and (3-2).~It should be noted, however, that \(\tau_{f}\) and \(\tau_{r}\), which determine the required degree of behavioural similarity to the oracle model, are not uniquely determined on technical grounds. Rather, they represent tolerances that must be specified in light of the particular context of application.

In addition, even where a model satisfies the behavioural criteria in Equations (3-1) and (3-2) at a particular point in time, that state cannot automatically be assumed to persist following subsequent modifications to the model or the system in which it is deployed\footnote{For a formal treatment illustrating the need to account for sequences of model updates and adaptive interactions when formulating machine-unlearning guarantees, see V. Gupta, C. Jung, S. Neel, A. Roth, S. Sharifi-Malvajerdi, C. Waites, Adaptive machine unlearning, Adv. Neural Inf. Process. Syst. 34 (2021) 16319--16330, at pp. 16321--16323.}. Such modifications may include further training, changes to the model architecture, or integration with another model. Following such a modification, the model may cease to satisfy the relevant behavioural criteria, and the appropriate reference model against which its behaviour is assessed may itself need to be reconsidered. The continued effectiveness of the unlearning procedure must therefore be reassessed, and the procedure may need to be recalibrated, reapplied, or replaced. Empirical research has, for example, shown that concepts suppressed by certain existing unlearning methods in text-to-image diffusion models may re-emerge following subsequent fine-tuning\footnote{N. George, K.N. Dasaraju, R.R. Chittepu, K.R. Mopuri, The illusion of unlearning: the unstable nature of machine unlearning in text-to-image diffusion models, in: Proceedings of the IEEE/CVF Conference on Computer Vision and Pattern Recognition (CVPR), 2025, pp. 13393--13402, at pp. 13395--13397. The study demonstrates that concepts suppressed by certain unlearning methods may re-emerge following subsequent fine-tuning, including fine-tuning on unrelated concepts. Its findings concern the particular text-to-image diffusion models and unlearning methods examined and do not establish that such re-emergence necessarily occurs in every case.}.

\subsubsection{Legal Evaluation of Machine Unlearning as Restoration}

This section applies the general legal framework governing restoration, discussed above, to the technical methods of machine unlearning. The question is whether, and to what extent, each method constitutes performance of an obligation of restoration.

\paragraph{Exact Unlearning and DP Unlearning: Their Potential and Limitations as Restoration}

At first sight, exact unlearning, as defined by Equation (1) may be regarded as constituting restoration to the original state under Article 121-2 of the Civil Code, because it creates a situation in which the unlearned model \(M_{U}\) is identical in distribution to a model obtained by retraining without the data to be forgotten.

The same applies to Machine Unlearning Informed by Differential Privacy. This approach defines unlearning as the simultaneous satisfaction of Equations (2-1) and (2-2). Where these inequalities are formulated over the distribution of models, setting \(\epsilon = \delta = 0\) creates a situation equivalent in distribution to the exact unlearning described above. It should therefore likewise be legally regarded as restoration to the original state.

However, as stated above, for a generally trained large-scale model for which no efficient exact-unlearning method is available, exact unlearning tends to entail enormous costs. Moreover, in the context of Machine Unlearning Informed by Differential Privacy, where a method involving the addition of noise is used, seeking to approach the condition \(\epsilon = \delta = 0\) as closely as possible and thereby guarantee stricter statistical indistinguishability may, depending on the mechanism, require a greater degree of perturbation. The utility of the model or of its observable outputs may therefore decline substantially\footnote{Guo et al. (n 59), pp. 3833, 3837--3839; A. Sekhari, J. Acharya, G. Kamath, A.T. Suresh, Remember what you want to forget: algorithms for machine unlearning, Adv. Neural Inf. Process. Syst. 34 (2021) 18075--18086, at pp. 18079--18080. These works support the existence of technical trade-offs between the strength of an unlearning guarantee and model utility or deletion capacity.}. Accordingly, where achieving the condition \(\epsilon = \delta = 0\) for a generally trained large-scale model would require full retraining, substantial degradation of model utility, or another procedure imposing comparably substantial costs, requiring such a procedure may, depending on the circumstances, impose a burden grossly disproportionate to the interest served by restoration and may therefore be regarded as incapable of performance under Article 412-2.

One possible response is to allow a permissible range of values for \(\epsilon\) and \(\delta\). However, the particular values to be adopted are not dictated by technical considerations alone. Rather, they must be determined by reference to considerations external to the formal definition, and no settled criteria for doing so presently exist. It is therefore necessary to move beyond an algorithm-centred approach---namely, one that asks how closely an algorithm contemplated for \((\epsilon,\ \delta)\)-unlearning approximates an algorithm capable of achieving exact unlearning---and instead to identify what state produced by unlearning may properly be characterised as restoration from a legal perspective.

The reason this article considers how the interests of employers and workers should be balanced in the context of collecting skills-and-traits data for AI training is that the resulting AI may replace the worker from whom those skills and traits originated, thereby causing that worker economic disadvantage, including unemployment following dismissal or a decline in their competitiveness in the labour market. The original state to be restored should therefore be understood as one in which such economic disadvantages do not arise. Although data reflecting the worker's skills and traits were in fact incorporated into the training process when the model was developed, restoration need not necessarily be confined to retraining that actually excludes those data or to exact unlearning that reproduces the distribution of the corresponding oracle model. For the purposes of legal restoration, a state in which the relevant economic disadvantage has been sufficiently eliminated may be regarded as sufficient, even if it falls short of exact distributional unlearning.

The parameters \(\epsilon\) and \(\delta\), however, do not directly measure whether the relevant outputs of the model continue to reproduce the worker's skills and traits. Rather, in~\((\epsilon,\ \delta)\)-unlearning, they bound the divergence between the probability distribution induced by the unlearning procedure and the corresponding distribution induced by retraining without the data to be forgotten\footnote{See Guo et al. (n 59), pp. 3832--3833. Guo et al. formulate certified removal by comparing the probability distribution induced by the removal mechanism with that induced by retraining without the data to be removed. The parameters therefore bound distributional divergence between the relevant procedures rather than directly measuring the reproducibility of any particular item of information in the model's outputs.}. Although such a distributional guarantee also constrains downstream observations of the resulting model, the values of~\(\epsilon\)~and~\(\delta\)~do not, by themselves, determine whether a particular skill remains reproducible or whether the resulting risk of labour substitution does not exceed a legally relevant threshold.

Accordingly, the parameters \(\epsilon\) and \(\delta\) do not, by themselves, determine whether legally relevant restoration has been achieved or whether the burden of achieving such restoration would render performance impossible under Article 412-2.

\paragraph{The Usefulness of Behavioural Unlearning and the Need for a Distinct Legal Assessment}

In light of the foregoing definition of restoration, an approach that evaluates unlearning by reference to the observable behaviour of the resulting model is particularly well suited to the legal assessment of whether restoration has been achieved. Under this approach, the inquiry focuses on the observable behaviour of the resulting model. The model may be modified through an appropriate unlearning procedure and evaluated iteratively until the available evidence supports the conclusion that it is no longer capable of reproducing the worker's skills or traits to an extent that creates a material risk of labour substitution or other economic disadvantage.

A behaviour-based evaluation does not prescribe any particular technical procedure for modifying the model. Gradient ascent may be used as one heuristic means of modifying the model so that the relevant behavioural criteria are satisfied, but other unlearning procedures may also be used for that purpose\footnote{J. Jang, D. Yoon, S. Yang, et al., Knowledge unlearning for mitigating privacy risks in language models, in: Proceedings of the 61st Annual Meeting of the Association for Computational Linguistics (Volume 1: Long Papers), Association for Computational Linguistics, 2023, pp. 14389--14408, at pp. 14390, 14392--14395, https://doi.org/10.18653/v1/2023.acl-long.805. The authors implement gradient ascent by reversing the ordinary loss-minimisation objective for the targeted token sequences and evaluate forgetting empirically through extraction-likelihood and memorisation measures. They also report that the effect of unlearning on general model utility varies according to factors including model size, the amount and domain of the data to be forgotten, and the manner in which unlearning is performed. Their findings concern the language models and unlearning procedures examined and do not establish that gradient ascent will have the same effects in every model or application.}. What matters for the present legal inquiry is not the particular procedure employed, but the observable behaviour of the resulting model. The behavioural criteria set out in Equations (3-1) and (3-2) provide a conceptual means of formalising behavioural similarity between an unlearned model and the corresponding oracle model. Where the oracle model is available, satisfaction of those criteria provides empirical evidence that the unlearned model approximates the behaviour of a model trained without the data to be forgotten.

An important practical limitation is that the corresponding oracle model will often be unavailable. Constructing that model would require retraining without the data to be forgotten, which is precisely the costly operation that machine unlearning is intended to avoid. Where the oracle model is unavailable, the differences in loss represented in Equations (3-1) and (3-2) cannot be directly measured. The tolerances \(\tau_{f}\) and \(\tau_{r}\) therefore provide conceptual benchmarks, but cannot ordinarily serve as operational criteria for determining whether restoration has been achieved. Accordingly, the legal assessment must be capable of being conducted without relying on an oracle model. Although it may not be possible to define a precise loss function that directly captures the legally relevant harm, the underlying idea of evaluating unlearning by reference to the model's observable outputs and capabilities remains applicable. The criterion for determining whether unlearning has been sufficient to achieve restoration should therefore be whether the post-unlearning model retains the capability to reproduce the worker's skills and traits to a degree that gives rise to a concrete risk of economic harm through labour substitution.

For present purposes, let \(R_{skills/traits}\left( M_{U} \right)\) denote the residual risk attributable to the model's capacity to reproduce the worker's skills and traits, including the resulting risk of labour substitution and economic disadvantage attributable to the training and subsequent use of the model. Let \(\tau_{LR}\) denote the legal-restoration threshold---that is, the maximum level of residual risk that may be regarded as legally acceptable for the purposes of restoration. The relevant condition for restoration may be expressed as follows:
\begin{equation}
R_{skills/traits}\left( M_{U} \right) \leq \tau_{LR}\tag{5}
\end{equation}

The determination of \(\tau_{LR}\) is a normative legal assessment rather than a technical one and should take account of the probability and severity of the economic disadvantage arising from the model's capacity to reproduce the worker's skills or traits, together with the nature and reversibility of that disadvantage. Where Equation (5) is satisfied, the residual risk attributable to the reproduction of the worker's skills and traits may be regarded as having been reduced to a level that does not exceed the legally acceptable threshold for restoration. In such a case, the requirements for restoration to the original state under Article 121-2 of the Civil Code may be considered satisfied.

The legal-restoration threshold \(\tau_{LR}\) should not be equated with the behavioural tolerance \(\tau_{f}\) in Equation (3-1). The former specifies the maximum legally acceptable level of residual risk, whereas the latter specifies an acceptable deviation in loss from the corresponding oracle model. Where the oracle model is unavailable, satisfaction of Equation (5) must be evaluated directly through task-specific tests of the model's capacity to reproduce the worker's skills or traits and the resulting risk of economic disadvantage.

The effects of an unlearning procedure on retained utility depend on the particular mechanism employed. In the case of gradient ascent, for example, sufficiently aggressive parameter updates may impair performance on retained information. The pursuit of restoration through unlearning therefore raises a separate question concerning the preservation of model utility. Let \(U_{retain}\left( M_{U} \right)\) denote the utility retained by the unlearned model, and let \(u_{\min}\) denote the minimum level of utility objectively required for the model to remain practically usable for its essential functions, rather than the level of performance preferred by the employer. For the purpose of assessing this constraint, the relevant condition may be expressed as follows:
\begin{equation}
U_{retain}\left( M_{U} \right) \geq u_{\min}\tag{6}
\end{equation}

When achieving the legally required degree of unlearning causes the utility of the post-unlearning model to fall below \(\left( u_{\min} \right)\), the employer will no longer be able to use the model in its business. As a result, the employer will effectively be compelled to incur substantial costs in developing a replacement model by training it from scratch. Accordingly, performance of the obligation to restore the original state may be regarded as impossible under Article 412-2 of the Civil Code.

The minimum-utility threshold \(u_{\min}\) should likewise not be equated with the behavioural tolerance \(\tau_{r}\) in Equation (3-2). Whereas \(u_{\min}\) specifies the minimum substantive level of utility required for the model to remain practically usable, \(\tau_{r}\) specifies an acceptable deviation in loss from the corresponding oracle model on the retained dataset. Where the oracle model is unavailable, retained utility must be assessed directly by evaluating whether the resulting model can continue to perform its essential functions at or above the level specified by \(u_{\min}\).

Thus, while \(\tau_{f}\) and \(\tau_{r}\) provide conceptual benchmarks for distinguishing forgetting from retained utility, they cannot ordinarily function as operational criteria because the corresponding oracle model is unavailable. Neither behavioural tolerance should therefore be equated with the corresponding substantive threshold. The legally relevant residual risk must instead be assessed directly by reference to the observable capacity of the resulting model to reproduce the worker's skills or traits and the resulting risk of economic disadvantage. Likewise, the minimum-utility threshold \(u_{\min}\) specifies the substantive level of utility required for the model to remain practically usable for its essential functions, whereas \(\tau_{r}\) merely expresses, at a conceptual level, an acceptable deviation in loss from the unavailable oracle model on the retained dataset. Retained utility must therefore be assessed directly by determining whether the resulting model can continue to perform its essential functions at or above the level specified by \(u_{\min}\).

Accordingly, where the post-unlearning model satisfies Equation (5), the substantive condition of restoration may be regarded as satisfied. Whether that state can be achieved without rendering the model practically unusable is a separate question, represented by Equation (6). These two conditions should not be collapsed into a single inequality or treated as constituting a single technical definition of either unlearning or restoration. Equation (5) concerns whether restoration has substantively been achieved, whereas Equation (6) imposes a distinct constraint relevant to the possibility of performance.

It may nevertheless be questioned whether unlearning assessed in this way can properly be characterised in legal terms as restoration to the original state.

The first objection is that this approach does not reproduce the counterfactual state in which the worker's skills-and-traits data were never used for training. Rather, it modifies the observable behaviour of the resulting model so that the residual risk attributable to the reproduction of those skills and traits does not exceed the legal-restoration threshold specified in Equation (5). The historical fact that the model was trained on data representing the worker's skills or traits remains unchanged, as indicated by \(M \sim \mathcal{A}(D)\). It might therefore be argued that this approach does not restore the original state---that is, the position that existed before the relevant data were used for training.

The interest principally addressed in this article, however, concerns the economic disadvantages arising from the combination of AI training and the subsequent industrial use of the resulting model. Where Equation (5) is satisfied, the residual risk of those disadvantages, including the risk of labour substitution, has been reduced to a level that does not exceed the threshold regarded as legally acceptable for the purposes of restoration. The resulting state is not historically identical to the position that existed before the relevant training occurred. Nevertheless, insofar as the economic disadvantage against which the obligation of restoration is directed has been sufficiently eliminated, the worker may be regarded, for the purposes of that obligation, as having been restored to a legally equivalent position. An unlearning operation that produces a model \(M_{U}\) satisfying the condition in Equation (5) may therefore be characterised as restoration to the original state even though it does not erase the historical fact that the worker's data were once used in training.

The second objection concerns the durability of that restored state following subsequent changes to the model. Further training, integration with another model, or other modifications may alter the model's observable behaviour so that it no longer satisfies the residual-risk condition in Equation (5). Such modifications may also affect the empirical relationships through which the behavioural tolerances \(\tau_{f}\) and \(\tau_{r}\) were calibrated to the restoration condition in Equation (5) and the utility constraint in Equation (6), respectively. The continued satisfaction of the restoration condition may therefore need to be reassessed following material modifications to the model.

Restoration is ordinarily envisaged as being accomplished through a one-off performance directed at re-establishing the position that existed before the relevant juridical act. It may therefore be questioned whether an arrangement requiring repeated reassessment or further intervention to maintain the restored state can properly be characterised as restoration. However, the fact that restoration takes the form of a one-off performance in many cases does not mean that it must necessarily be understood in this way as a matter of principle.

Where a practicable unlearning operation can produce a model \(M_{U}\) satisfying the condition in Equation (5), refusing to characterise that operation as restoration merely because it does not recreate the historical state in which the worker's data were never used for training would leave the worker limited to monetary remedies. Permitting the worker to require the employer to reduce the relevant residual risk to a level that does not exceed \(\tau_{LR}\) would provide more effective protection than limiting the worker to monetary compensation after the relevant disadvantage has materialised. The possibility that subsequent modifications to the model may require reassessment does not alter this conclusion. Rather, where such a modification may cause the model no longer to satisfy the restoration condition, the employer should be required to reassess that condition before further industrial use and, where necessary, to undertake further unlearning.

Here, it should again be recalled that the content of restoration must be distinguished from the separate question whether performance of that restoration may be demanded under Article 412-2 of the Civil Code. Even where the legally relevant residual risk has been reduced to a level satisfying Equation (5), whether assessed directly or with the assistance of the corresponding \(\tau_{f}\), and the resulting state is therefore capable of being characterised as restoration, the resulting model cannot be used for industrial purposes if its utility falls below \(u_{\min}\). In such a case, the employer would have no alternative but to abandon the use of the model or to retrain it without the data to be forgotten. The former would require the employer to forgo the use of a model developed at substantial cost, while the latter would likewise entail enormous retraining costs. Where these burdens are grossly disproportionate to the interest protected by restoration, performance of the obligation may therefore be regarded as impossible under Article 412-2, with the result that performance of restoration cannot be demanded.

Accordingly, \(\tau_{LR}\) serves to specify the substantive content of the ``original state'' under Article 121-2, while Equation (5) provides the corresponding criterion by which that state is assessed directly from the observable behaviour of the resulting model. By contrast, \(u_{\min}\) specifies the minimum level of practical utility that must be preserved if restoration is to be achieved without rendering the model unusable, while Equation (6) connects that technical constraint to the separate question of impossibility of performance under Article 412-2. The behavioural tolerances \(\tau_{f}\) and \(\tau_{r}\) retain conceptual significance in distinguishing forgetting from retained utility, but, in the absence of the corresponding oracle model, they do not themselves determine whether restoration has been achieved or whether its performance remains possible.

\section{Concluding Remarks}

The analysis yields two principal conclusions concerning the legal treatment of employers' use of workers' skills and physical traits for AI training. First, whether an employer may lawfully direct workers to cooperate in the collection of such data should be assessed in two stages: whether the direction has a contractual basis and, if so, whether the exercise of that contractual authority is lawful, in particular whether it constitutes an abuse of rights. Second, where those limits are exceeded and the relevant data have already influenced a trained model, machine unlearning may, in appropriate circumstances, constitute restoration, subject separately to the limits governing impossibility of performance. These conclusions provide a legal framework for reconciling employers' interest in training AI with workers' interest in avoiding the economic disadvantages that may result from being learned by AI.

With respect to the first conclusion, the two matrices developed in this article structure the second-stage assessment of the lawfulness of the exercise of contractual authority, namely whether that exercise constitutes an abuse of rights. Matrix 1 provides the primary assessment by comparing the employer's investment in the acquisition or development of the relevant skills, or in enhancing the economic value of the relevant traits, with the worker's own contribution. Matrix 2 supplements that assessment by comparing the degree of worker cooperation required for the digitisation of their skills and traits with the seriousness of the resulting disadvantage. As a general rule, Matrix 2 has a supplementary role, particularly where Matrix 1 does not yield a clear conclusion. Exceptionally, however, Matrix 2 may support a finding of abuse even where Matrix 1 would otherwise point towards a finding of no abuse, if the disadvantage to the worker is exceptionally serious and the degree of cooperation required is excessive. The converse should not ordinarily follow: where Matrix 1 indicates that the employer's investment is limited while the worker's contribution is substantial, the comparatively limited degree of cooperation or disadvantage identified under Matrix 2 should not, by itself, reverse the finding of abuse.

The second conclusion concerns restoration. Where a void direction has already resulted in workers' data being used for AI training, restoration need not necessarily recreate the counterfactual state in which those data were never used. Exact unlearning and machine unlearning informed by differential privacy allow restoration to be assessed by reference to the state of the model itself, in comparison with a model trained without the data to be forgotten. The legal assessment of restoration need not, however, be confined to such an approach. Where behavioural evaluation provides sufficient evidence that the residual capacity of the model to reproduce the worker's skills or traits no longer creates a risk of labour substitution or other economic disadvantage above a legally acceptable threshold for restoration, the resulting state may be treated as legally equivalent to the state that restoration is intended to re-establish. The question whether that state can actually be required must, however, be kept distinct from the question of what constitutes restoration. If achieving the required state would reduce model utility below the level necessary for the model to perform its essential functions, the employer would in effect have to abandon the model or retrain it without the data to be forgotten. The resulting cost and effort, particularly those required for retraining, may then be considered grossly disproportionate to the interest protected by restoration, with the result that performance may be regarded as impossible. In that event, the worker may be confined to monetary remedies, including restitution in value and, where applicable, damages, and may therefore be unable to obtain relief that actually removes the source of the economic disadvantage.

The problem examined in this article cannot be adequately addressed by data-protection law alone. It requires a contractual framework in the employment context that integrates the technical characteristics of AI into legal analysis. As the foregoing analysis has shown, the central question is how the worker's ``interest in not being learned by AI'' should be reconciled with the employer's ``interest in training AI'' in relation to the economic value embodied in the worker's skills and physical traits. Although this article examines that question primarily through Japanese labour and private law, comparable issues may arise in other jurisdictions where contractual authority and the limits on its lawful exercise similarly determine whether employers may require such cooperation, and where restoration or other remedies may likewise be available. The analysis developed here may therefore serve as a starting point for further examination of these issues in the particular legal context of each jurisdiction.

\section*{Note}
An earlier version of part of the analysis, entitled ``Workers' Rights not to be learned for AI: General Legal Framework Suggested from Japanese Labour Law Context'', was accepted for presentation at the 24th Workshop on the Economics of Information Security (WEIS 2025) following the workshop's review process. The workshop paper was made available on the WEIS website as an open-access paper in its informal proceedings. The present article has since been substantially revised and extended. In particular, it develops a more complete two-stage analysis of the contractual basis and lawful exercise of managerial authority, substantially reworks the two matrices and their role in the legal analysis, and adds a separate remedial analysis of machine unlearning, restoration and impossibility of performance.

\end{document}